%% file: manuscript.tex
\documentclass{article}
\usepackage{iclr2027_conference,times}
\usepackage{float}
\usepackage{amsmath,amssymb,graphicx,booktabs,tabularx,array,microtype,url,hyperref,placeins,xcolor,pdflscape}
\hypersetup{colorlinks=true,citecolor=blue,urlcolor=blue,linkcolor=blue,pdftitle={Agent as a Bench: What Do AI-Generated Tests Contribute to Evaluation?},pdfauthor={Fengshuo Liu, Zeyuan Wang, Jing Wang, Lie Luo, Ying Liu, Ruize Sun, Zhenghan Song, Yanran Li}}
\title{Agent as a Bench: What Do AI-Generated Tests Contribute to Evaluation?}
\iclrfinalcopy
\author{Fengshuo Liu, Zeyuan Wang, Jing Wang, Lie Luo\\
\bfseries Ying Liu, Ruize Sun, Zhenghan Song, Yanran Li}
\newcommand{\unk}{\textsc{Unknown}}

\newcommand{\Bplus}{B_+}

\newcolumntype{P}[1]{>{\raggedright\arraybackslash}p{#1}}

\begin{document}
\maketitle
\lhead{\small Agent as a Bench}\rhead{\small Preprint}
\begin{abstract}
\spaceskip=.23em plus .12em minus .10em\relax\pretolerance=-1\tolerance=4000\looseness=-1
When one AI system writes tests for code produced by another, how can we tell whether to trust those tests? A test that catches a bug during development may miss a different bug in the next program. We propose a protocol for measuring what generated tests add to the full benchmark suite and which known errors they still catch with fewer inputs. An agent develops tests with feedback from a few programs. We fix the inputs before testing other solutions to the same tasks. On HumanEval, we used the task description to verify one error missed by the full suite. We confirmed no further cases on 120 programs chosen in advance. On MBPP+, one task allowed fractions, yet all 104 tests used integers. Two negative fractions exposed an error in a passing program. We fixed the input before checking a second archive. Six more programs passed the suite but made the same error. Even when the full suite catches an error, a short suite may miss it. In one HumanEval comparison, eight generated inputs per task caught five of six failing programs. Eight existing inputs caught three when chosen at random and four when chosen using failures seen during development. The gain came from one date task. On the development programs, both alternatives caught more failures. On 2026 USACO tasks, the same protocol exposed errors in accepted Gold and Platinum submissions. The protocol shows which verdicts a new test can change and which known failures a shorter suite may miss, helping benchmark authors decide which tests to keep when they can afford to run only a few inputs per task.
\end{abstract}

\section{Introduction}
\begin{figure}[H]
\centering
\includegraphics[width=0.93\linewidth]{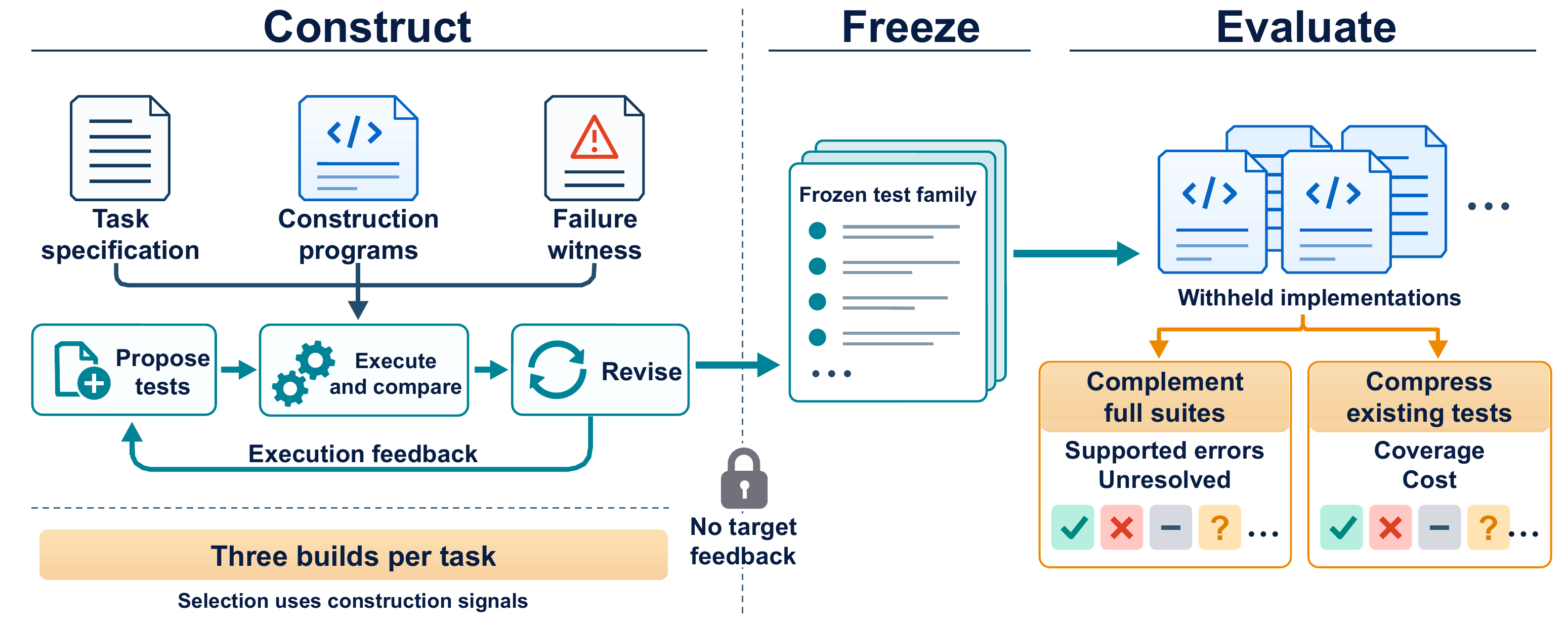}
\caption{\textbf{How we evaluate AI-generated tests.} The starting input is one for which a program and the reference solution give different answers (the failure witness). On the other programs, we check whether the generated tests expose errors the full suite missed. We also check which of the full suite's failures we can reproduce with fewer inputs.}
\label{fig:workflow}
\end{figure}

To test a program, we give it an input and check whether its answer is correct. If an AI designs tests using a few programs, will those tests catch errors in other solutions to the same problem? Figure~\ref{fig:workflow} shows how we find out. The agent reads the problem, proposes test inputs, and revises its tests after seeing how the programs respond. We then keep the tests fixed and run them on a separate set of solutions.

What a generated test contributes depends on what the benchmark would catch without it. Figure~\ref{fig:workflow} compares additions against the full suite and short suites against alternatives of the same size. Suppose a program passes the full suite. Can a new test show that the program still gives a wrong answer? In our study, a program had to return the longest string in a list. When the list contained a single empty string, the program returned \texttt{None}. The correct answer was the empty string itself. A generated test exposed this error after the program had passed the full suite. We call this \emph{complementation}.

Now suppose the full suite already catches the error. A date checker in our study rejected valid dates outside a narrow range of years. Only a few inputs in the full suite exposed the mistake, so a small selection could easily miss it. A generated test that tried a year outside that range still caught it. We call this use \emph{compression}. When AI helps evaluate AI \citep{perez2023modelwritten,bowman2022oversight}, benchmark authors also need to decide which tests to keep. We examine whether results during test development help them make that choice.

We began with HumanEval, originally developed to evaluate Codex \citep{chen2021codex}. Its short task descriptions let us check whether a particular answer is wrong, and the expanded EvalPlus suite gives us a stronger set of tests to compare against \citep{liu2023evalplus}. Most programs flagged for a difference from the reference during development already failed the expanded suite. We confirmed the longest-string error among the programs that passed. In a separate group of 120 programs chosen in advance, we confirmed no additional error.

The eight-input comparison also depended on which programs we tested. Among six CodeLlama programs on four tasks that failed the full suite, generated tests caught five. Eight existing inputs caught three when chosen at random and four when chosen using failures seen during test construction. The entire gain came from the date task. On the development programs, both ways of selecting existing inputs caught more failures than the generated tests did.

To check whether the procedure transferred to MBPP+, we generated tests for a new set of tasks. One task allowed fractions, yet all 104 official tests used integers. Two negative fractions exposed an error in a program that passed the suite. We fixed that input before checking a second archive, where six of the 15 suite-passing implementations of that task gave the same wrong answer. On an input released by CodeT \citep{chen2023codet}, a program returned the requested average as $1$ and the reference returned 1.0. The task permits both, so we kept the passing verdict. Before adding a test, show a program that passes the full suite and explain why its answer to the new input is wrong. Before shortening a suite, run equally small alternatives on the same programs and report which errors each one misses.

\section{Related work}
\label{sec:related}
Prior work studies how to generate tests for regression and fault detection, how to select tests for a smaller suite, and how to measure a suite's effectiveness. These settings differ in what information is available when tests are built and what counts as evidence that they work.

\paragraph{Regression test filters can discard tests that expose faults.}
Regression test generators use the current implementation to guide test construction. CoverUp and TestForge refine tests using execution results and code coverage \citep{pizzorno2025coverup,jain2025testforge}. TestGen-LLM retains tests that build, pass repeatedly, and increase coverage \citep{alshahwan2024testgen}. Requiring a test to pass is useful when the aim is to preserve existing behavior. If the implementation is faulty, however, that requirement can remove the very test that reveals the fault. \citet{mathews2024design} observed discarded tests that failed on faulty code but passed on the reference implementation. We check discrepancies against the task specification before counting them as additional errors.

\paragraph{A counterexample for one implementation may miss faults in another.}
Targeted generators use information about the program under test to find inputs on which it fails. ProbeGen searches for inputs that distinguish implementations \citep{allamanis2025probegen}, and TrickCatcher compares a program with generated variants \citep{liu2025trickcatcher}. CodeHacker targets individual competition submissions \citep{shi2026codehacker}, while the targeted task in TCGBench supplies a faulty solution to the generator \citep{cao2025tcgbench}. A test found this way may depend on a mistake specific to the supplied program. ProbeGen also discusses reusing probes. We test reuse by fixing the inputs before running them on other solutions, so failures in the evaluation programs cannot guide input selection.

\paragraph{Suite reduction cannot expose faults that every input in the original suite misses.}
Suite reduction selects existing tests that preserve a requirement such as branch coverage \citep{yoo2012regression}. EvalPlus first expands HumanEval, then selects inputs using branch coverage and failures on modified reference programs and model-generated solutions. It evaluates the reduced suite on solutions from a model held out during selection \citep{liu2023evalplus}. This design tests whether a subset retains its effectiveness on other programs. An error missed by every input in the expanded suite, however, remains undetectable in any subset. We therefore use the full suite to check for omissions and compare equal-sized sets of inputs to measure how many known failures they retain. Table~\ref{tab:rebuttal-reducer} gives the separate comparison with the published EvalPlus reducer.

\paragraph{Mutation scores can be weak predictors of real fault detection.}
Mutation testing measures how often a test suite distinguishes a deliberately modified program (a \emph{mutant}) from the original. \citet{just2014mutants} found that tests detecting mutants also tended to detect real faults in the projects studied. \citet{papadakis2018mutation} found only a weak correlation after controlling for suite size. For model-generated tests, the association between code coverage and fault detection depends on whether the generator sees correct or faulty code \citep{zhao2026correlation}. CodeT uses agreement between generated tests and programs to rank candidate solutions \citep{chen2023codet}. To evaluate the tests themselves, we record which model-generated solutions actually fail on each input.

We therefore freeze the generated tests before reuse and report separately which errors they uncover beyond the full suite and which known failures they still detect with fewer inputs.

\section{What we measure}
\label{sec:quantities}
We evaluate tests on implementations of the same task. The agent receives feedback from a few implementations (the \emph{construction programs}) and we run the resulting tests on others (the \emph{targets}). Each attempt to generate tests is a \emph{build}. Before running a build on any target, we freeze the generator and its seed-determined input order. These, together with the stored reference outputs and the build’s acceptance status, form its test package.

\paragraph{Selecting a build.}
For each task, three builds start with the same input. We compare choosing a build using construction feedback with choosing one uniformly at random. New@$k$ measures what the remaining inputs contribute. For each task, we count targets whose first recorded difference from the reference occurs in slots 2 through $k$, divide by all targets for that task, and average the resulting fractions across tasks. A target already detected in the first slot remains in the denominator. This selection score records output differences. Establishing that a test exposes an error missed by the full suite requires a separate check.

\paragraph{Complementation: errors missed by the full suite.}
A target counts as an additional detection when it passes the full EvalPlus suite (the original tests plus the added inputs), yet gives a wrong answer on a generated input. We check that the task specification allows the input and rules out the answer. In the fixed HumanEval panel, all 120 targets enter the denominator, including those that fail the full suite or have an unresolved outcome (six targets on each of 20 tasks, Equation~\ref{eq:complement}).

\paragraph{Compression: detections retained with fewer inputs.}
Here the eligible targets pass the original tests and fail the full suite. Retention is the fraction of these targets that a shorter set of inputs still detects. We first calculate retention within each eligible task and give each task equal weight (\emph{task-macro retention}). Our prespecified goal was 95\% on this measure. We also report the fraction across all eligible targets pooled together (\emph{target-micro retention}). Tasks with no eligible targets are listed separately.

\paragraph{Uncertainty.}
An input may be missing, an execution may be inconclusive, or the specification may leave the correct answer unclear. For the complementation and compression comparisons, we report the lowest and highest scores compatible with the recorded outcomes. When two methods share an unknown outcome, both receive the same resolution in each paired comparison. These bounds describe uncertainty about the programs we tested. We separately resample whole tasks to estimate how the comparison varies with the mix of tasks.

\section{How we generate and compare tests}
\label{sec:design}
For each HumanEval task, we develop tests using one set of solutions and evaluate them on other solutions to the same task. GPT-5.6-Luna (medium reasoning) writes the input generator. Archived CodeGen-6B programs provide execution feedback \citep{nijkamp2023codegen}, and archived Mistral-7B programs serve as the initial evaluation targets \citep{jiang2023mistral}. We exclude exact and near-duplicate source code shared between the construction and target sets.

\paragraph{Generating and revising inputs.}
Our main procedure, C, starts with a valid input on which a construction program and the reference implementation give different answers. All three builds for a task share this starting input. For each build, the agent writes a small program that samples further inputs. We run eight sampled inputs on the construction programs and the reference, give the agent the results, and allow one revision. We then check the revised generator on eight inputs. We accept it if its code parses and at least one input can be executed. If it fails, we generate tests by mutating the starting input and include the failed build in the construction cost (Appendix~\ref{app:methods}).

\paragraph{Freezing the evaluation inputs.}
Before testing the targets, we fix a sequence consisting of the shared starting input followed by 31 slots generated with fresh seeds. C8 uses the first eight slots of this sequence, including the starting input. C32 uses all 32. An invalid input, a duplicate, or an inconclusive execution consumes its slot without replacement. These budgets count inputs at evaluation time. We account for the cost of constructing the tests separately.

\paragraph{Comparing tests at the same budget.}
With eight slots, we compare generating inputs with selecting inputs from the existing suite. Random8 selects eight suite inputs by a fixed hash ranking. Greedy8 uses failures on construction programs to select inputs that together detect as many of those programs as possible, with fixed rules for ties and unused slots. At 32 slots, SuiteGreedy32 applies the same greedy rule. Boundary32 uses 32 tests designed from the task specification with AI assistance, including inputs near likely boundaries. All choices are fixed before target outcomes are available.

Table~\ref{tab:panels} lists the programs used for build selection, the search for additional errors, and the retention comparisons. Some programs appear in more than one study, including the exploratory comparisons in Appendix~\ref{app:generators}.

\begin{table}[h]
\centering\small
\caption{Programs and tasks in each comparison. Some programs appear in more than one comparison.}
\label{tab:panels}
\begin{tabularx}{\linewidth}{@{}P{.29\linewidth}P{.20\linewidth}X@{}}\toprule
Study & Programs / tasks & Selection and suite results\\\midrule
Selection & 2,584 / 162 & Retrospective; three builds per task.\\
Additional errors (screen) & 81 / 36 & Selected for a mismatch; 18 pass the full suite.\\
Additional errors (fixed panel) & 120 / 20 & Six per task, fixed before running the tests.\\
Retention (development) & 87 / 24 & 18 programs on seven tasks fail the full suite.\\
Retention (CodeLlama) & 39 / 21 & Six programs on four tasks fail the full suite.\\
Repeat and larger-budget checks & 27 further; 66 previously tested & Separate checks with different sets of programs.\\\bottomrule
\end{tabularx}
\end{table}

\paragraph{Verifying additional errors.}
The expanded suite uses its own reference implementation to determine which targets pass. To establish that a generated test exposes an error in a target that passed, we check that the task description permits the input and rules out the target's answer \citep{barr2015oracle}. For the fixed panel, we record the specification judgments for each input before running the targets, with AI assistance. All programs run in restricted containers.

\section{Build acceptance explains most of the selection gain}
\label{sec:selecting}
For each of 162 HumanEval tasks, we had three builds from procedure C. We asked whether their construction results could help us choose a build that detects more mismatches on other programs. The baseline gives each of the three builds an equal chance. Our rule first prefers accepted builds, then prefers the build that detected mismatches in the most construction programs during the final eight-input check. Tied builds receive equal weight. We compare the rules using New@32, the task-average fraction of all targets whose first recorded mismatch occurs in slots 2 through 32. The shared first input already detected mismatches on 58.74\% of targets. These targets remain in the denominator.

\begin{figure}[H]
\centering\includegraphics[width=\linewidth]{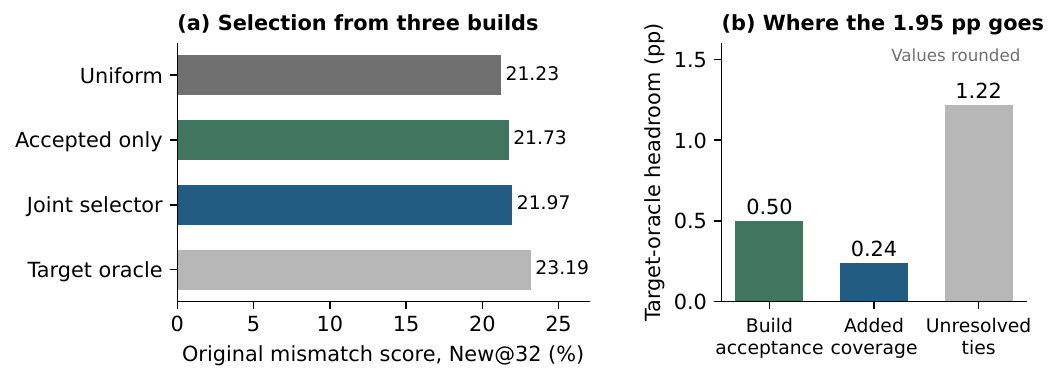}
\caption{Choosing among the same three builds per task. Panel (a) compares random choice, acceptance alone, the full selection rule, and the best choice after seeing target outcomes (target oracle). Panel (b) decomposes the 1.95-point gap between random choice and this hindsight benchmark. Acceptance and the construction-program failure count (coverage) recover 0.50 and 0.24 points, respectively. The remaining 1.22 points arise where builds tie under our rule but differ on the targets. Values are rounded.}
\label{fig:selection}
\end{figure}

Figure~\ref{fig:selection}(a) shows the primary comparison. The full selection rule raised New@32 from 21.23\% under random choice to 21.97\%, a gain of 0.74 percentage points (95\% task-bootstrap interval, 0.30 to 1.26 points). At this budget, 14 tasks improved and none declined.

To understand the gain, we examined an intermediate rule after observing the result. It chooses uniformly among accepted builds, or among all three if none passed. Acceptance required code that parsed and at least one executable input. In total, 466 of 486 builds passed. Choosing on acceptance alone raised the score to 21.73\%, recovering 0.50 of the 0.74 points. Using the construction-program failure count as a second selection criterion added 0.24 points across five tasks. Thus about two thirds of the observed gain came from preferring builds that passed the acceptance check.

Appendix~\ref{app:selection} reports shorter budgets, the hindsight comparison, and the additional cost of constructing three builds.

\section{Finding errors the full suite misses}
\label{sec:complementing}
\paragraph{Most mismatches overlap the stronger suite.}
Of 2,584 development programs, 509 pass the original HumanEval tests, 2,041 fail, and 34 remain unresolved. Among the 509 passes, 81 programs on 36 tasks show a mismatch under at least one of our procedures. The full EvalPlus suite already rejects 63 of these 81 programs. Of the 18 that pass, we confirm one error using a generated input; the other 17 remain unresolved.

\paragraph{A missed longest-string error.}
HumanEval/12 asks for a longest string from a list and returns \texttt{None} only for an empty list. Given the list \mbox{\texttt{[""]}}, which contains one empty string, the program returns \texttt{None}. Both reference implementations return the empty string. C finds the error at slot 11 of build 0 and D finds it at slot 5 of build 2. Re-execution reproduces the error and confirms that the program passes the original tests and matches the expanded reference on all 936 archived suite inputs (Appendix~\ref{app:rebuttal}).

Replaying 8,694 positions in the frozen input sequences for the 18 programs recovers 1,711 previously unobserved positions. Six observations point to the same error above. Other observations include differences in output representation, ambiguity about Unicode, invalid inputs and unresolved executions. With 17 unresolved labels, between one and 18 of these programs may contain errors. Figure~\ref{fig:visual-residual} gives the full breakdown.

\subsection{No confirmed additional error in the fixed panel}
\label{sec:prospective}
Before testing, we select six archived CodeLlama programs on each of 20 known tasks \citep{roziere2023codellama}. Earlier studies supplied the task list. We exclude HE22 because all available groups of similar programs overlap with previously seen code. For each of the 120 targets, we run the original and full suites, three frozen C32 builds, Boundary32 and SuiteGreedy32. We fix the rules for choosing among C32 builds before the tests (Appendix~\ref{app:prospective}).

\begin{figure}[H]
\centering\includegraphics[width=\linewidth]{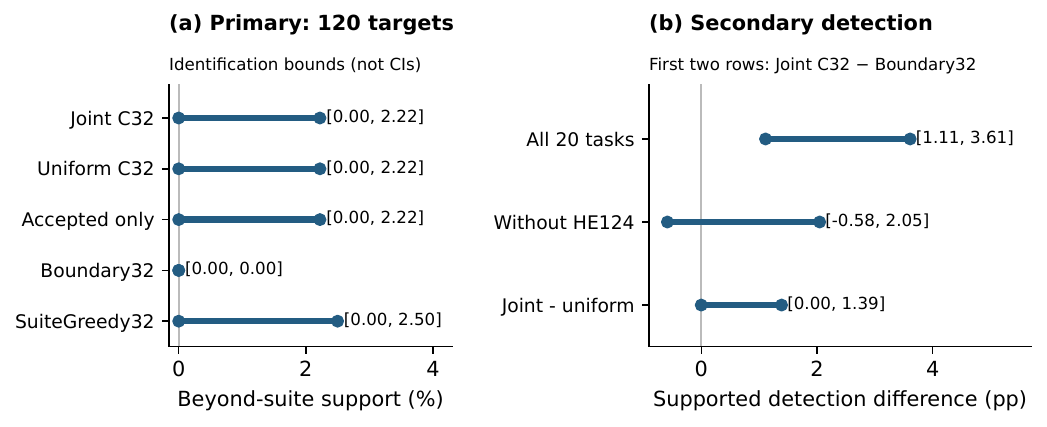}
\caption{Prospective results and a post hoc sensitivity check. Bars span the lowest and highest scores consistent with unresolved results on this fixed panel. Primary complementation counts supported detections on complete-suite passes, keeping all 120 targets in the denominator. Secondary detection includes suite-caught errors. Right: first two rows, joint C32 minus Boundary32; last, joint minus uniform. Omitting HE124 removes the positive lower bound of the secondary joint-minus-Boundary advantage; the primary analysis is unchanged.}
\label{fig:confirmation}
\end{figure}

The full suite passes 40 programs, rejects 77 and leaves three unresolved (Figure~\ref{fig:confirmation}). No method confirms an additional error on a suite-passing program. For C32, all three choice rules give a range of 0 to 2.22\% over the fixed panel. The upper endpoint comes entirely from missing inputs or uncertain executions. The paired difference between our selection rule and either uniform or accepted-only choice is exactly zero.

\paragraph{Errors already caught by the suite.}
When we count these errors too, the range for C32 with our selection rule is 61.94--64.44\%. Its paired advantage over Boundary32 is 1.11--3.61 percentage points. The advantage over either uniform or accepted-only C32 is 0--1.39 points. Removing HE124 in a follow-up analysis changes the Boundary32 contrast to $[-0.58,+2.05]$ points and the uniform contrast to zero. Appendix~\ref{app:prospective} gives the full comparison and explains which observations are unresolved.

\begin{table}[h]
\centering\small
\caption{Two errors from the fixed panel. Both programs pass the original tests and fail the full suite.}
\label{tab:witnesses}
\begin{tabularx}{\linewidth}{@{}lX P{.30\linewidth}@{}}\toprule
Program & Observed error & Which tests detect it?\\\midrule
HE124/130 & Returns \texttt{True} for \mbox{\texttt{01-1-1900}}, contrary to the two-digit day rule used in this comparison. & C32 build 2 detects it; Boundary32 misses it.\\
HE82/10 & Treats a string of length 121 as having prime length, although $121=11^2$. & Boundary32 detects it; all three C32 builds miss it.\\\bottomrule
\end{tabularx}
\end{table}

Among the four programs that pass the original tests and fail the full suite, both methods expose errors on three (75\% target-micro retention). They differ on the two examples in Table~\ref{tab:witnesses}. The single date program gets the same total weight as all three prime-length programs under task-macro averaging, yielding 83.33\% for C32 with our selection rule and 50\% for Boundary32.

\section{Which detections survive with eight inputs?}
\label{sec:compressing}
We compare C8 with Random8 and Greedy8 on programs that pass the original tests and fail the full suite. We first use a development panel, then run the same fixed inputs on a separate set of CodeLlama programs.

\begin{figure}[H]
\centering\includegraphics[width=\linewidth]{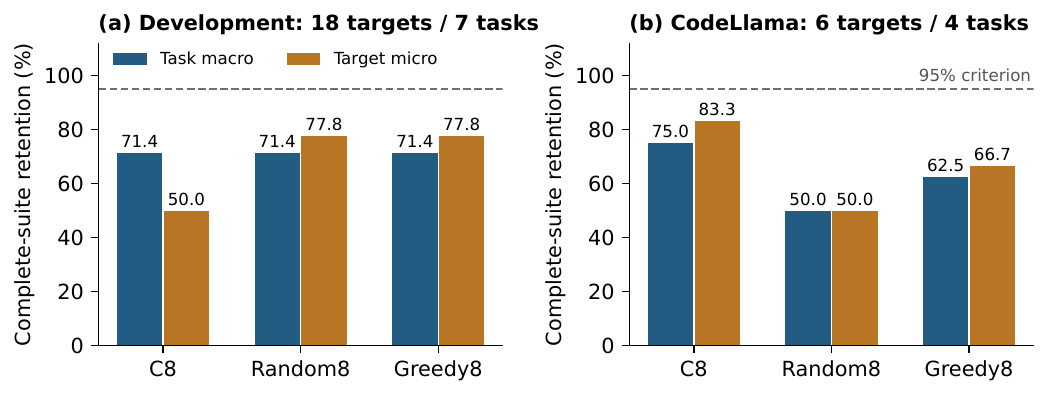}
\caption{Eight-input retention on the development and CodeLlama programs. Task-macro retention averages across tasks with at least one program rejected by the full suite. Target-micro retention pools those programs. Every favorable difference for C8 in the CodeLlama comparison comes from the date task HE124.}
\label{fig:compression}
\end{figure}

\paragraph{Development programs.}
Of 87 programs, the full suite passes 62, rejects 18 on seven tasks and leaves seven unresolved. C8 detects 9 of the 18 failures; Random8 and Greedy8 each detect 14. All three reach the same task-macro retention, $5/7=71.43\%$, below the prespecified 95\% goal (Figure~\ref{fig:compression}). Compared with C8, Random8 misses one HE0 program and Greedy8 misses one HE124 program, while each catches six HE22 programs that C8 misses. All three miss three HE123 programs. The paired task-bootstrap interval for the task-macro difference is $[-42.86,+42.86]$ percentage points for both comparisons. Figure~\ref{fig:visual-compression} shows the counts by task.

\paragraph{CodeLlama programs.}
We fix the source list, 24 task specifications and test inputs before running the programs. Of 186 candidates, 66 pass the original tests, 117 fail and three remain unresolved. Using at most the first two passes per task gives 39 programs on 21 tasks. The other three tasks have no pass. The full suite rejects six programs on four tasks, passes 32 and leaves one unresolved. C8 detects five of the six, Random8 three and Greedy8 four. Task-macro retention is 75\%, 50\% and 62.5\%, respectively. The differences of 25 and 12.5 percentage points over Random8 and Greedy8 have four-task bootstrap intervals of $[0,75]$ and $[0,37.5]$ points. All favorable differences occur on HE124.

\paragraph{Other builds and the published EvalPlus reducer.}
On these same six programs, the three original C8 builds detect five, three with two unresolved, and five, respectively. The published EvalPlus reduction procedure selects inputs using branch coverage and failures on modified reference programs and model-generated solutions. We run it on the four tasks, using the fixed CodeGen construction programs for selection and keeping all original tests. It detects the same five programs as C8 build 0, using 9, 14, 8 and 27 inputs across the four tasks, compared with eight per task for C8. Appendix~\ref{app:rebuttal} describes the adaptation and the individual outcomes.

\paragraph{Execution time.}
On the 18 development programs rejected by the full suite, C8 and both subsets each take approximately six seconds, compared with 14.05 seconds for the full suite. Wider timing differences across all 87 programs are concentrated on programs with uncertain resource outcomes. Construction time was incompletely recorded, and both generated tests and suite subsets can be reused (Figure~\ref{fig:visual-cost}).

\subsection{Why the year error is easy to miss}
\label{sec:mechanisms}
\begin{figure}[H]
\centering\includegraphics[width=\linewidth]{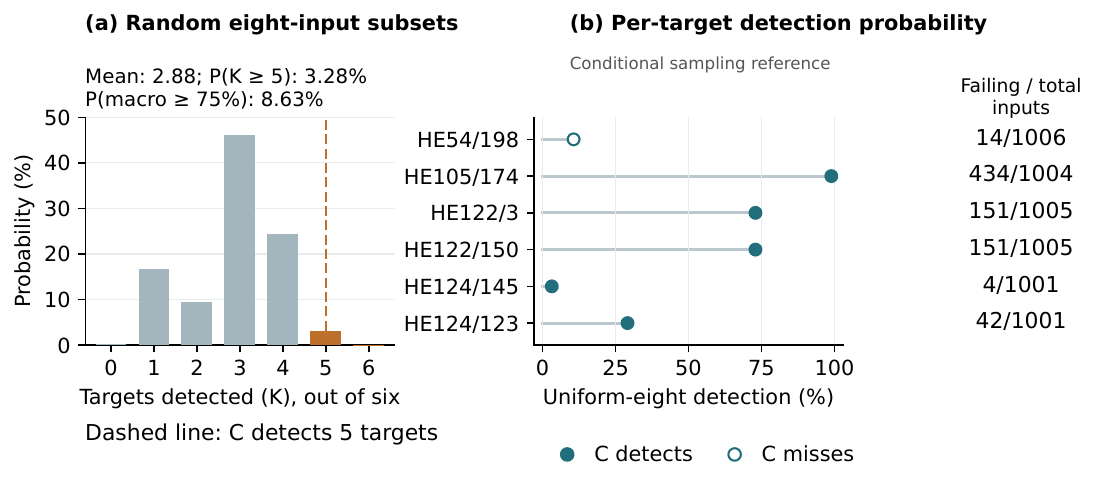}
\caption{Finite-pool reference on six suite-rejected targets. Left: the exact distribution of detections from uniform-eight sampling, preserving within-task dependence; orange bars mark at least five detections, and the dashed line marks C's observed five. Right: per-target sampling detection probabilities and failing/total suite input counts; filled markers are C's observed rejections. The 3.28\% tail is a conditional sampling probability, not a method-comparison $p$-value.}
\label{fig:exact-reference}
\end{figure}

Figure~\ref{fig:exact-reference} gives the exact sampling distribution and each program's detection probability. HE124/145 incorrectly rejects years outside 2000--2020. Just four of the 1,001 inputs in the full suite expose the error, so eight inputs drawn uniformly without replacement have a 3.16\% chance of finding it. C8 tries \texttt{12-09-8842}, an input outside the suite that the specification accepts and the program rejects. Greedy8 misses only this additional detection relative to C8. Random8 also misses HE124/123, for which the original and expanded references disagree on whether \texttt{04-012-2003} is valid. Giving every method zero credit on HE124/123 still leaves C8 12.5 percentage points ahead of both subsets on the same four-task average. Appendix~\ref{app:compression} gives the exact sampling calculation and the full scoring comparison.

\paragraph{What changed after revision?}
We run the initial and revised date generators with the same seeds. Build 0's initial generator uses the wrong function name. Calling that existing function directly exposes the year error at slot 7, as does the revised generator. Build 1 returns invalid argument batches before and after revision. Build 2 first finds the error after revision, at slot 3. These outcomes show when fixing the interface sufficed and when the sampled inputs changed. They cannot isolate the effect of feedback from variation in a model's revision (Appendix~\ref{app:rebuttal}).

\paragraph{Where more generated inputs still miss an error.}
The remaining 27 programs that pass the original tests yield five more full-suite rejections. Three meet our prespecified rule for errors exposed by few suite inputs. They cover two non-date task and error combinations, short of the three planned. Across these programs, C's three eight-input builds average 50\% task-macro retention, tied with the specification-based tests; the greedy suite subsets reach 100\%. Using 32 inputs improves detection of HE0 and HE18 programs, but all three C32 builds still miss HE54/198, which incorrectly ignores letter case. Boundary32 catches it. All nine qualified construction programs pass the inputs that reveal this error, so preferring inputs that make construction programs fail cannot favor those inputs on that signal (Appendices~\ref{app:compression} and~\ref{app:rebuttal}).

\clearpage
\section{Discussion}
\label{sec:discussion}
The longest-string and date examples illustrate different contributions: one test changed a full-suite verdict, while the other preserved a known detection at eight inputs. On the fixed HumanEval panel, we confirmed no additional error. On the development panel, C8 and both subsets had the same task average, although C8 caught fewer programs. In a separate 17-input comparison, the frozen generator and replay of construction inputs caught the same 25 of 45 programs that passed their shared starting test (Appendix~\ref{app:reuse-comparison}).

\paragraph{Applying the procedure to MBPP+.}
One program passed all 104 official tests on a task that permits fractions, but returned $4.75$ instead of $2.25$ for the product of two $-1.5$ values modulo 5. The same frozen input exposed the error in six more suite-passing programs. A CodeT input produced $1$ instead of the reference's $1.0$; both satisfy the task. With eight inputs, generated and greedy tests caught 69 and 57 of 93 eligible programs in the larger archive. The task-bootstrap interval for the difference includes zero. Both caught two of three eligible fresh Luna solutions (Appendix~\ref{app:mbpp-transfer}).

\paragraph{Transfer to the 2026 USACO contests.}
We applied both checks to C++ submissions from the 2026 USACO contests. On the first six problems, a Gold submission passed all 13 official files but gave the wrong answer when all transfers took place at one barn. We kept the protocol fixed for five eligible problems from the Third Contest. A Platinum submission passed all 21 official files but returned a negative sum of distances when several cases shared a file. With eight files per problem, generated tests, greedy selection and random selection caught 15, 21 and 23 of 24 known failing programs on the first panel, respectively. On the third-contest panel they caught 13, 14 and 14 of 15 (Appendix~\ref{app:usaco-transfer}).

\paragraph{What construction results can tell us.}
Acceptance explains most of the selection gain in the original mismatch score. A failure-based selection rule has no signal when every construction program passes an input, as on HE54. In Table~\ref{tab:generator-results}, two Terra builds with feedback sample only length-five inputs on HE82 and lose detections. Removing HE82 makes the interval for Sol's difference include zero. Each arm reuses 120 programs across 20 tasks for 360 program--build observations, leaving the effect of feedback unresolved across model samples (Appendix~\ref{app:generators}).

\paragraph{Limitations.}
The main HumanEval comparisons use one generator. The MBPP+ checks reuse 20 function-level tasks, and exploratory comparisons with other generators cover only 20 tasks. Screening reduces source overlap; pretraining exposure remains uncontrolled. Retention panels are small and differ in source model and screening. Build selection reuses development outcomes.

We used AI-assisted judgments to decide whether a disagreement with the reference violated the task specification. We checked false rejections against one canonical implementation per task; rates on other correct implementations remain unknown. The reported ranges depend on recorded unknowns and specification judgments. Incomplete construction records limit cost estimates. Broader evaluation requires independent specification checks, complete cost accounting and repository-level tasks such as SWE-bench \citep{jimenez2024swebench}.

\section{Conclusion}
\label{sec:conclusion}
For benchmark authors, adding a test and choosing one for a shorter suite are different decisions. Our protocol evaluates both on programs held out during test construction. Freeze the candidate tests before running them on those programs. For \textbf{complementation}, add a test when a program passes the full suite but gives a demonstrably wrong answer on the new input. Report the input, the answer and the task requirement it violates. For \textbf{compression}, compare equally small suites on the same programs and keep the combination that catches the most known failures. A test can earn its place here even when the full suite already catches the error. We applied these checks across HumanEval, MBPP+ and the 2026 USACO contests. Benchmark authors can repeat them as models change to establish which verdicts should change and which failures a smaller budget would leave undetected.
\label{maintext:end}
\clearpage
\section*{AI use statement}
The lead author wrote the research motivation and rationale for checking both additional and retained detections, chose the model roles and interpreted the benchmark results. AI tools helped develop hypotheses and protocols, generate tests and samplers, implement and analyze experiments, assist specification judgments, and prepare the manuscript and figures. Checks included numerical replay, isolated reruns and scoring-rule tests. The authors take responsibility for the paper and released materials.

\section*{Ethics statement}
This study evaluates generated code tests on public programming benchmarks and archived model-generated implementations; it does not recruit human participants or collect personal data. Generated programs and tests can be unsafe to execute, so reuse requires appropriate isolation and resource limits. Passing a finite test suite must not be treated as a correctness or security guarantee. We report unresolved outcomes and the limits of AI-assisted semantic review to reduce the risk of overstating reliability. Benchmark and software reuse remains subject to upstream licenses and attribution requirements; the numerical exports do not grant new rights over upstream artifacts.

\section*{Reproducibility statement}
The \href{https://github.com/Adkid-Zephyr/agent-as-a-bench/tree/main/evidence}{public code release} provides generated samplers, frozen inputs, recorded outcomes, analysis code and figure scripts for the HumanEval experiments. Its README gives reproduction commands and a map from results to source files. Appendices~\ref{app:mbpp-transfer} and~\ref{app:usaco-transfer} report the MBPP+ and USACO transfer checks. The source package compiles this manuscript. Re-executing the original programs also requires the upstream program corpus and execution environment described in Appendix~\ref{app:reproduction}.

\begingroup
\interlinepenalty=10000
\nocite{chen2021codex}
\bibliography{references}
\endgroup
\bibliographystyle{iclr2027_conference}
\clearpage
\appendix
\section{Construction protocol and study boundaries}
\label{app:methods}
\subsection{Sampling, generation, and application}
The original construction universe is all 164 HumanEval tasks. HumanEval/50 and /53 lack distinct new target groups after static exclusions, leaving 162 evaluable tasks. Targets are selected in source order from remaining Mistral groups, without target-outcome screening, with at most sixteen per task. HE22 has fourteen and HE45 ten targets. The total is 2,584 distinct implementations. Three separately sampled builds per task share specifications, donor, witness and construction pool; 7,752 build-target applications are not 7,752 independent programs.

Exact source, normalized AST, and token grouping are computed jointly across archived producers within each task. Near-duplicate token 5-gram edges use Jaccard similarity at least 0.85 and size ratio at least 0.85; connected components retain transitive links. Targets exclude prior exposure, scanned donor groups and final construction groups. This prevents known static overlap without proving semantic independence.

The donor is the first program in the bounded source-order scan with successful but unequal donor/reference outputs on a legal input. Remaining constructor slots are filled in source order. If no witness is found, a single shared seed-search request can return at most sixteen bounded inputs. Qualification uses JSON positional arguments with limits on size, nesting, finite numeric magnitude and task-specific types. The implemented contract is a bounded domain, not proof of full natural-language specification coverage. Partial original/extended-reference qualification on HE17 and HE78 remains unresolved.

Construction responses contain bounded executable samplers. For C, initial eight-input execution supplies all construction-pool and reference outcomes to one revision; the final eight-input check has no additional repair. Parseability and at least one executable input suffice for retention. Application freezes a witness-plus-31-input sequence using fresh seeds. Stored hashes link code, metadata, acceptance, domain/comparator version and the concrete sequence. Invalid, repeated and inconclusive positions are consumed without replacement. Definite mismatches stop later batches; already-executed batch tails remain charged. Ordinary exceptions count as mismatches only on legal inputs with supported successful reference outcomes; timeouts, missing dependencies and relevant environment failures remain \unk.

\subsection{Original policy family}
\begin{table}[h]\centering\small
\caption{Original policies; retention is policy-specific and not a common semantic-quality threshold.}
\begin{tabularx}{\linewidth}{@{}lXrr@{}}\toprule
Policy & Construction rule & Retained & Fallback\\\midrule
R & Replay the shared witness. & --- & ---\\
M+ & Bounded boundary and failure-preserving mutations; no model revision. & --- & ---\\
A & Paired on/off generation with input-property, donor contrast and diversity checks. & 184 & 302\\
B & Shared A initialization where eligible; on-only generation, donor-error and diversity checks. & 360 & 126\\
C & Ordinary execution-feedback generation with one revision. & 466 & 20\\
D & Continue pair search after an initial error, using one revision. & 472 & 14\\\bottomrule
\end{tabularx}\end{table}
All retention/fallback denominators are 486 attempts. M+ alternates boundary and failure-preserving channels after the witness; empty channels replay the witness. A declares an input-only predicate, sampler, edit path, edit rule and preserved features. Host-computed task-specific properties, not model-supplied checks alone, validate them. Four final fresh pairs must pass legality/relation checks, contain at least three distinct on-inputs, and meet at least three on-mismatches and at most one off-mismatch. Only the on-generator is deployed. B instead requires eight legal, decidable condition-satisfying inputs, at least six distinct and six donor mismatches. A--B thus changes input allocation, contrast information and acceptance; it is not an isolated causal effect of off-feedback. D selects an untried behavior-cluster pair when available and can reuse an existing pair otherwise. It does not reproduce another paper's trained verifier.

\clearpage
\section{Construction selection: full rule and numerical checks}
\label{app:selection}
For task $t$, build $b$, and input budget $k$, let $q_{tb}(k)$ be a deployment score and $\pi_t(b)$ a construction-only choice distribution. Selection utility against uniform choice among three builds is
\begin{equation}
 \Delta_{\mathrm{sel}}(k)=\frac1T\sum_t\sum_{b=1}^{3}\left[\pi_t(b)-\frac13\right]q_{tb}(k).
 \label{eq:selection}
\end{equation}

Let $a_{tb}\in\{0,1\}$ indicate acceptance, and $c_{tb}$ count constructor programs rejected in the final eight-input check. Joint selection assigns equal probability to builds with the lexicographically maximal pair $(a_{tb},c_{tb})$. Uniform assigns $1/3$ to each build. Accepted-only chooses uniformly among accepted builds, reverting to uniform if none are accepted. Original outcomes use the stored lower-credit mismatch policy: unknowns do not become positive detections. The target oracle maximizes the observed deployment score and is only a diagnostic upper comparator over these same three artifacts.

\begin{table}[h]\centering\small
\caption{Retrospective selection of C packages. Scores are original New@$k$ in percent; increments and intervals are percentage points. New@32 is primary. Bootstrap uses 10,000 task resamples, seed 20260914. Secondary intervals are descriptive and unadjusted.}
\begin{tabular}{rrrrr}\toprule
Slots & Uniform & Joint & Gain [95\% interval] & Best build gain\\\midrule
8 & 19.53 & 20.29 & +0.75 [+0.27,+1.29] & 2.80\\
16 & 20.77 & 21.48 & +0.71 [+0.26,+1.24] & 2.07\\
32 & 21.23 & 21.97 & +0.74 [+0.30,+1.26] & 1.95\\\bottomrule
\end{tabular}\end{table}
At 32 slots, the exported joint gain is 0.739455 pp: 0.501543 pp from acceptance and 0.237912 pp from additional coverage. Their ratio gives the 67.8261\% acceptance share. The latter gain comes from HE124, HE141, HE119, HE75 and HE43. The acceptance ablation was requested after reading the primary result and is labeled post hoc. On the 145 tasks where all three builds are accepted, joint gain is 0.244 pp; HE124 and HE141 account for 88.24\% of that subgroup increment. This subgroup does not replace the 162-task denominator.

The oracle score is 23.186728\%; its headroom over uniform is 1.954733 pp, of which joint selection captures 37.8289\%. All-score ties occur on 128 tasks, of which 22 have target variation; 36 tasks have any target-side headroom. Highest-score tie loss at 32 slots is 1.215278 pp and ranking loss is zero. At eight slots there is also approximately 0.08 pp ranking loss. C@8 joint selection improves fifteen tasks and worsens three, precluding an inference of universal no harm from the zero observed losses at 32 slots.

\paragraph{Costs and unknowns.}
Both selectors over the same three builds share their sunk costs. Relative to drawing one new build, three-build construction has three times the expected historical model-cost attribution. The whole-panel token-equivalent cost bounds are [2.4059,5.0849] USD for three builds and [0.8020,1.6950] USD for one uniformly chosen build. They are accounting proxies, not invoices, and do not include a complete execution-cost comparison. Raw C records retain 992 final-construction unknown cells and 4,265 target unknown slots at 32 inputs; these are different record types and remain unresolved.

\paragraph{Original policy context.}
At 32 slots, A--B over all 162 tasks is $-2.38$ pp with interval $[-4.37,-0.55]$; on the 112 paired-eligible tasks it is $-1.15$ pp with interval $[-2.49,+0.15]$. A--C is $-11.57$ pp over all tasks. These original-comparator results locate the central C policy; they do not establish semantic fault-coverage differences. Other policies' retrospective selectors are preserved in the numeric export. No outcome-dependent choice of a new winning method or revised scoring rule is introduced in this manuscript.

\paragraph{Replay.}
The analysis command in Appendix~\ref{app:reproduction} recomputes selection scores from the three build outcomes on each task.

\clearpage
\section{Prospective confirmation: endpoints and evidence}
\label{app:prospective}
\paragraph{Task frame and freeze timeline.}
The frame was inherited from the 21 tasks in the earlier depth and selection study, not freshly sampled from the 162-task study. Its IDs coincide with the 21 tasks having selected original-test-passing targets in the preceding CodeLlama compression panel. Earlier development, compression and depth/selection results were therefore available; this is a prospective test on unused implementations of known tasks.

The static preparation specification was fixed on 14 September 2026 at 11:40 UTC, ordering candidates by a fixed salted SHA256 of task ID and archive member. It inspected 200 archived programs per task and excluded components linked to previously exposed programs or references. HE22's 200 programs formed 13 components, all blocked; the other 20 tasks each supplied six unused components. The revised 120-target scope was frozen at 13:04 UTC before any target execution. New original-test, complete-suite and method outcomes did not determine inclusion. The inherited frame is not treated as a random task sample; this preparation record does not independently establish how the antecedent study originally chose its task frame.

The eligible HumanEval IDs are 0, 15, 18, 24, 25, 54, 59, 71, 74, 78, 79, 82, 87, 101, 105, 107, 114, 122, 124 and 136. Appendix~\ref{app:reproduction} describes how to check the resulting panel and its outcome bounds.

Let $D_m(j)$ denote supported detection and $\Bplus(j)=\mathrm{pass}$ a complete base-plus pass. With $n_t$ implementations per task, complementation is
\begin{equation}
 G_m=\frac1T\sum_t\frac1{n_t}\sum_{j\in t}
 \mathbf 1\{\Bplus(j)=\mathrm{pass}\}\,D_m(j).
 \label{eq:complement}
\end{equation}
Choice rules average $D_m(j)$ over frozen build probabilities. Fixing $n_t=6$ and $T=20$ keeps all 120 targets, including suite failures and unknowns.

The prospective study fixes 20 known HumanEval tasks, six unused CodeLlama targets per task, the three C32 builds, Boundary32, SuiteGreedy32 and choice rules before target outcomes. HE22 remains a recorded structural omission from the earlier 21-task universe. Semantic cards cover 3,097 of 3,200 fixed method slots; 63 are unsupported and 40 historical missing/invalid. Cards were fixed before outcomes through AI-assisted specification analysis and checks, not external human adjudication.

All 1,264 operations have receipts: four canaries, 40 reference reproductions, 100 semantic validations, 160 canonical controls and 960 target operations. Original tests pass 47 and reject 73; complete base-plus passes 40, rejects 77 and leaves three unknown. All canonical B0/base/plus controls pass. Of 100 canonical method packages, 97 are supported PASS and three UNKNOWN, with no definite supported rejection. These canonical controls do not represent all correct programs.

\begin{table}[h]\centering\small
\caption{Lowest and highest detection rates consistent with the results on all 120 programs. Task and program averages coincide because each task has six programs.}
\begin{tabular}{lrr}\toprule
Rule & Additional errors (\%) & All supported errors (\%)\\\midrule
Joint C32 & [0,2.22] & [61.94,64.44]\\
Uniform C32 & [0,2.22] & [60.56,64.44]\\
Accepted-only C32 & [0,2.22] & [60.56,64.44]\\
Boundary32 & [0,0] & [60.83,60.83]\\
SuiteGreedy32 & [0,2.50] & [57.50,60.83]\\\bottomrule
\end{tabular}\end{table}

\paragraph{Paired bounds.}
Joint-minus-uniform/accepted-only primary increments are exactly $[0,0]$; joint-minus-Boundary is $[0,2.22]$ pp and joint-minus-SuiteGreedy is $[-2.50,2.22]$ pp. Shared unknowns are completed jointly. Corresponding all-target detection contrasts are $[0,1.39]$, $[0,1.39]$, $[1.11,3.61]$ and $[1.11,6.94]$ pp; these secondary advantages do not replace the primary endpoint.

\paragraph{Upper-bound decomposition.}
The five definite suite passes with historical missing method slots are HE25/187, /75, /86 and HE59/30, /82. Each carries at most one-third unresolved build weight, totaling $5/(3\cdot120)=1/72$. HE25/144 and /18 have both suite uncertainty and missing method slots, totaling $1/180$. HE15/193 has execution uncertainty in both plus and C32 build 2, totaling $1/360$. Thus $1/72+1/180+1/360=1/45=2.2222\%$. HE25's affected build lacks eight historical slots and HE59's lacks one. The protocol does not retrospectively fill them.

\paragraph{Omission sensitivity.}
The post hoc data-only check deletes each of the 20 tasks in turn, keeping equal task weights on the remaining 114 targets. Omitting HE124 gives joint-minus-Boundary all-target detection $[-1/171,7/342]$, or $[-0.5848,+2.0468]$ pp; joint-minus-uniform is $[0,0]$. This sensitivity check does not alter the primary 120-target denominator, reclassify unknowns, or constitute a new prospective test.

\paragraph{Conditional support and concrete witnesses.}
The original-pass/base-plus-reject set comprises three HE82 targets and HE124/130. Joint C detects the date-width violation with the selected-build probabilities in the frozen rule, while Boundary32 detects HE82/10's composite-length failure missed by all three C builds. Both detect the other two HE82 targets. Joint retention is 83.33\% macro and 75\% micro; Boundary retention is 50\% and 75\%. Joint's macro advantage over uniform/accepted-only remains $[0,16.67]$ pp. All four targets have a supported witness in the measured-method union, which is not an independently exhaustive semantic truth set.

\clearpage
\section{Compression supports, exact reference, and repeatability}
\label{app:compression}
\paragraph{Development support.}
The compression panel contains 24 tasks, 87 original-test passes and 96 construction implementations. The complete-suite outcomes are 62 passes, 18 rejections and seven unknowns. The 18 rejections span seven tasks. C8 detects nine, M+8 two, D8 one, and both suite subsets fourteen. C8 and both subsets each have $5/7$ task-macro retention. Omitting any single support task leaves their macro retention between 66.67\% and 83.33\%. These are finite-panel sensitivities and remain below the 95\% target; they do not prove a population-level impossibility of compression.

HE22 depends on the distinction between the original reference's \texttt{isinstance(x,int)} and the expanded reference's \texttt{type(x)==int}. It remains in the primary suite-policy analysis. Reducing its weight can change rankings; omitting it raises C's macro retention to 83.33\%. All 120 development package-prefix reference checks pass, establishing compatibility at those inputs without settling intended bool/int semantics. Only 30 of Greedy8's 192 slots add construction coverage; the remaining 162 follow saturation. Its 78/96 constructor detections exceed Random8's 66/96, but their target counts agree at 14/18.

\paragraph{Producer comparison.}
The independently selected archival producer is CodeLlama-7B at temperature 0.8. Filtering checks signatures, prior exposure, normalized AST overlap and near-clone components. Supply is eight candidates per task except two on HE22. All 186 original-test screens complete before selecting at most the first two definite passes per task, giving 39 targets over 21 tasks. Complete base-plus results are 32 passes, six rejections on four tasks and one unknown. All 63 package-reference checks pass. C8 detects 5/6, Random8 3/6 and Greedy8 4/6. All positive C-minus-control task contrasts occur on HE124. The four-task bootstrap intervals reported in the main text are verified by enumerating all $4^4$ resamples.

An archived semantic spot-check flags C8's HE124/123 witness \texttt{04-012-2003} as format-policy-sensitive: the expanded reference returns \texttt{False}, whereas the original reference parses the day as 12 and returns \texttt{True}. C8 and Greedy8 reject this target; Random8 passes. The reported retention counts remain suite-policy comparisons, not independently certified semantic fault estimates. This case is distinct from HE124/145's normal-format year-range error.

\paragraph{Withholding format-sensitive credit.}
A new post hoc sensitivity retains the same six targets and four tasks but gives every method zero detection credit on HE124/123. C8 then retains 4/6 targets and both subsets 3/6; macro retention is 62.5\% versus 50\% for each subset, a +12.5-pp contrast. The positive comparison with both controls therefore remains without credit on that target. This is a diagnostic scoring stress test, not a semantic relabeling, independent certification of the other targets, or a population confidence bound. The analysis group in Appendix~\ref{app:reproduction} recalculates it from the six stored program outcomes.

Only HE122 and HE124 have nonempty rejected-target support in both panels. On these common tasks, C-minus-Random macro retention changes from 0 to +50 pp, while C-minus-Greedy decreases from +50 to +25 pp. Yet the latter whole-panel contrast rises from 0 to +12.5 pp. Thus changes in support can reverse the apparent direction of improvement. An archived symmetric decomposition separates within-common-task differences, common-task reweighting and entry/exit of support; it is descriptive because target implementations also differ.

\paragraph{Exact random-subset reference.}
If a fixed target fails $K$ of $N$ input IDs, a uniform sample of eight distinct IDs detects it with probability
\begin{equation}
 p_8(N,K)=1-\frac{\binom{N-K}{8}}{\binom N8}.
 \label{eq:hypergeometric}
\end{equation}

The full-matrix six-target support has no unknown cells. IDs with equal arguments remain distinct sampling units. For each task, group IDs by their joint target-failure mask. Sampling eight without replacement induces a multivariate hypergeometric law; aggregating masks and convolving independent task draws yields the joint detection-count and macro-retention distributions. The expected count is 2.8776/6 and expected macro retention 49.67\%. The probabilities of detecting zero through six targets are, in order, 0.177\%, 16.628\%, 9.507\%, 46.017\%, 24.394\%, 3.170\% and 0.108\% (rounded). The chance of detecting at least five targets is 3.28\%, while the chance of reaching at least 75\% task-macro retention is 8.63\%. These are finite-pool sampling probabilities conditional on observed outcomes, not inferential evidence that a learned method has a corresponding population error probability.

\begin{table}[h]
\centering\small
\caption{Conditional checks of the local compression result. These populations are not independent additions to one common denominator.}
\begin{tabularx}{\linewidth}{@{}P{.25\linewidth}X P{.27\linewidth}@{}}\toprule
Check & Observed result & What it addresses\\\midrule
Exact suite-sampling reference & Expected 2.8776/6 detections and 49.67\% macro; probability of at least C's five detections 3.28\%. & A random design over the observed input pool.\\
Three C8 builds; sparse support 3 targets / 2 tasks & Macro detection 100\%, 0\%, 50\%; mean 50\%. Three boundary packages each reach 50\%. & Repeatability on a small selected support.\\
32-slot depth; non-date supported set 5 / 4 & C builds reach 75\%, 50\%, 75\%; Boundary32 reaches 100\%. & More inputs and a specification boundary control.\\\bottomrule
\end{tabularx}
\label{tab:checks}
\end{table}

\paragraph{Repetition and depth.}
The remaining 27 of 66 original-test passes are retained before new base-plus outcomes; they yield 21 passes, five policy rejections and one unknown. A fixed sparse-witness rule requires an unknown-free complete matrix, a supported witness and at most 1\% failing input IDs. Three targets qualify: two near-clone HE0 distance-comparison errors and one HE18 case-fold error, only two independent non-date families. This does not meet the planned three-family supply condition. C8 macro values are 100\%, 0\%, 50\%; each of three boundary packages obtains 50\%, and existing suite Greedy8 obtains 100\%.

The subsequent depth analysis uses already exposed targets. Its non-date supported population has five targets on four tasks; C32 builds score 75\%, 50\%, 75\%, versus Boundary32's 100\%. All C32 builds miss HE54/198. Adding C inputs to an eight-input construction-coverage selector yields 75\%, matching the previous Greedy8; its increment over the equally selected suite-plus-boundary control is $[0,25]$ pp, with raw policy decisions identical on all 66 targets. The difference is semantic certainty on a boundary input, not an additional observed rejection. No new policy rejection appears among 53 complete-suite-passing targets; eight C32 cells remain unknown from missing/invalid slots.

\paragraph{Construction coverage and missing fault information.}
The broader lesson is about the source of retention: a package needs inputs for the faults it will encounter. Greater coverage of a small construction pool does not guarantee those inputs. In the development comparison, Greedy8 raises constructor coverage from 66/96 to 78/96 without changing its 14/18 target detections. In the later HE54 diagnostic, all nine available qualified constructors pass inputs that expose the target error. These finite-pool examples explain a limitation of the observed feedback, without showing that specifications, source text or better construction populations cannot supply the missing information.

\input{followup}

\clearpage
\section{Reproducing the HumanEval results}
\label{app:reproduction}
The \href{https://github.com/Adkid-Zephyr/agent-as-a-bench/tree/main/evidence}{public repository} includes a numerical record of the HumanEval studies. The verification script, \texttt{verify.py}, is at the top level of that repository. From there, run \texttt{python3 verify.py --group} followed by a group name in Table~\ref{tab:replay-groups}. Each command checks the release-file hashes first.

\begin{table}[h]\centering\small
\caption{Reproduction commands for HumanEval. Each row names the records used by the command and the comparison a reader can check.}
\label{tab:replay-groups}
\begin{tabularx}{\linewidth}{@{}lXX@{}}\toprule
Group & Records & What the check establishes\\\midrule
\texttt{analysis} & Frozen build scores, program outcomes and input-level records & Recalculates selection gains, fixed-budget retention and the same-six-program comparison.\\
\texttt{prospective} & Suite and method outcomes for each of 120 targets & Recalculates bounds on additional detections, including unresolved outcomes.\\
\texttt{repetition} & Repeated tests on the same target programs & Checks how many detections persist across builds.\\
\texttt{depth} & Results at different input budgets and construction-time choices & Compares greater sampling depth with selecting among builds.\\
\texttt{rebuttal} & Paired date samplers, witness outputs and reducer selections & Checks the matched-seed and published-reducer comparisons in Appendix~\ref{app:rebuttal}.\\\bottomrule
\end{tabularx}
\end{table}

\paragraph{What replay covers.}
Running \texttt{python3 verify.py} checks all groups. The repository also gives commands for regenerating the figures. These checks reconstruct comparisons from stored outcomes. Re-executing the original programs requires the corresponding upstream code, dependencies, reference versions and execution limits. Missing inputs and inconclusive executions retain their original status in the replay.

\paragraph{Interpreting a rejection.}
A complete-suite pass establishes agreement on the tested inputs. A generated input can challenge that verdict only if the task permits the input and rules out the answer. Agreement with the canonical program alone cannot establish how frequently other correct programs would be rejected. The sensitivity analyses keep the original outcomes visible when a different reading of the task would change their interpretation.

\clearpage
\section{Additional visual evidence}
\label{app:visual-evidence}
\begin{figure}[h]
\centering
\includegraphics[width=\linewidth,height=.68\textheight,keepaspectratio]{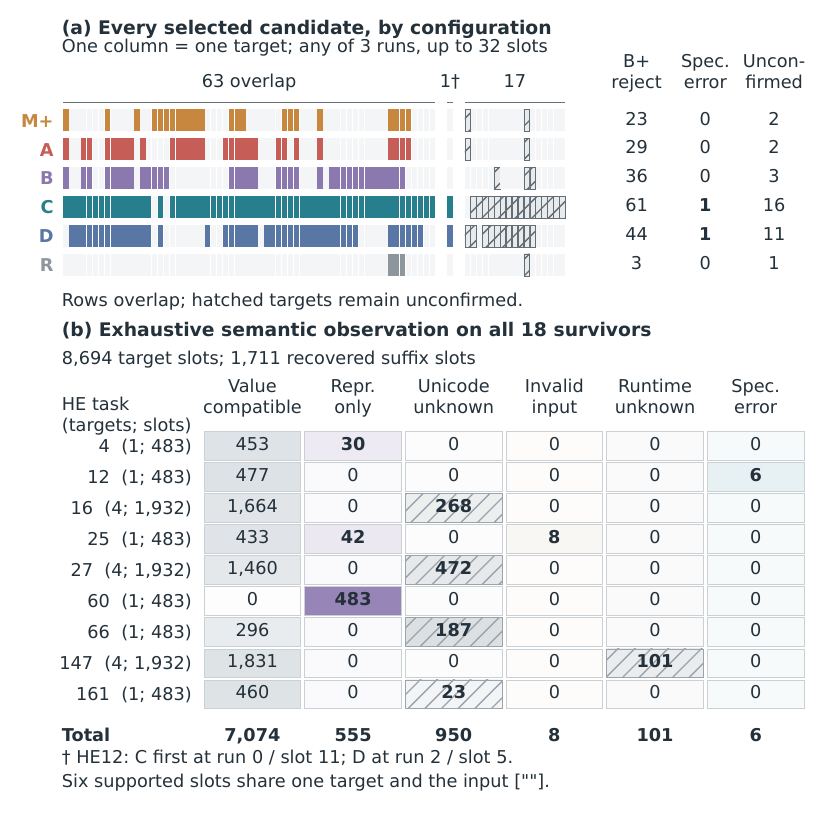}
\caption{All 81 mismatch-selected development targets and all 8,694 frozen slots on the 18 complete-suite survivors. Rows in the upper panel overlap. The six specification-supported slots in the lower panel refer to one HE12 target and one input, shared by C and D. Hatching retains uncertainty; unconfirmed targets are not certified correct or declared false positives. The prospective panel is separate.}
\label{fig:visual-residual}
\end{figure}

\begin{figure}[h]
\centering
\includegraphics[width=\linewidth,height=.68\textheight,keepaspectratio]{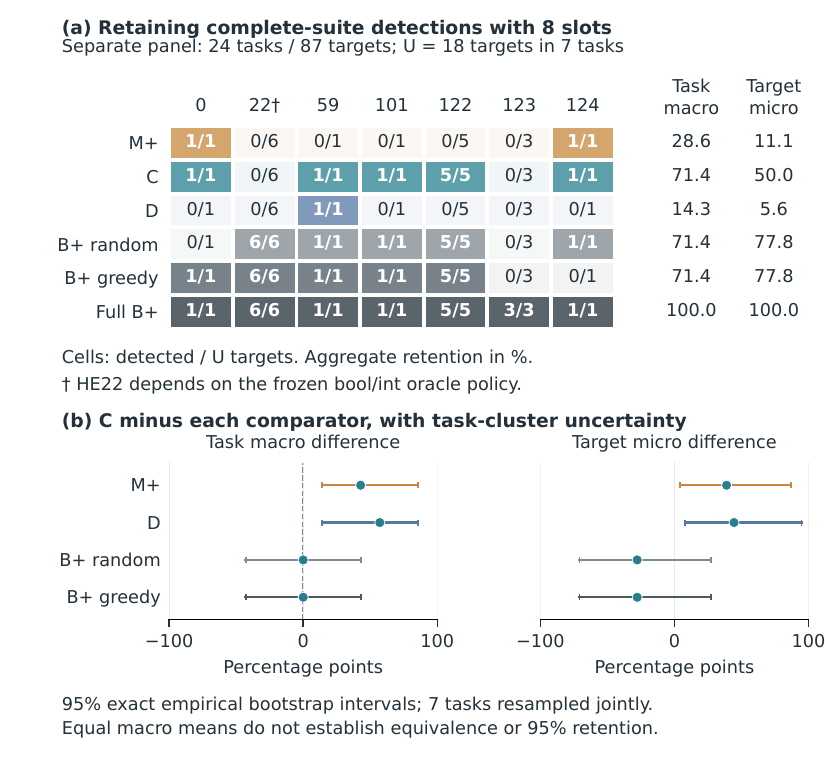}
\caption{Development compression on 18 suite-rejected targets across seven nonempty tasks. Cells show detected/available targets; macro and micro weightings differ. The dagger marks policy-sensitive HE22. Paired differences use exact enumeration of the empirical seven-task cluster bootstrap. Equal macro estimates establish neither equivalence nor the fixed 95\% retention criterion.}
\label{fig:visual-compression}
\end{figure}

\begin{figure}[h]
\centering
\includegraphics[width=\linewidth,height=.68\textheight,keepaspectratio]{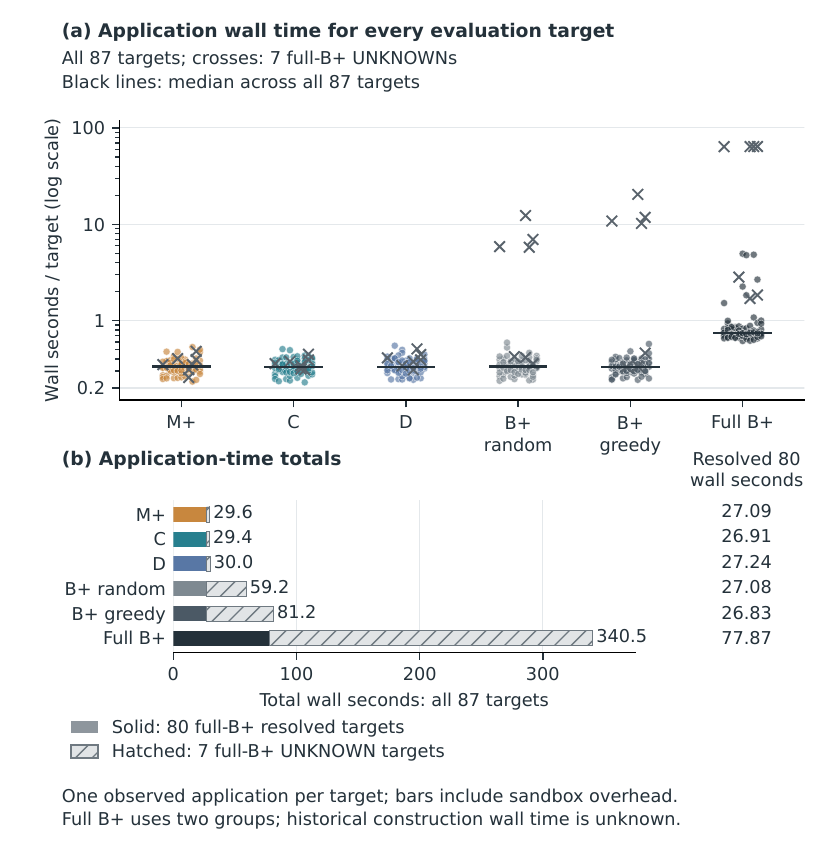}
\caption{All 87 development-compression targets remain in the application-time plot. Crosses mark the same seven full-suite UNKNOWN targets. Total wall time is separated by that fixed status; the other 80 targets are also reported. Full B+ uses separate base and plus groups; small packages use one. Sandbox overhead is included, while construction wall time and timing-repeat uncertainty are unavailable. These observations do not establish an end-to-end speedup.}
\label{fig:visual-cost}
\end{figure}

Figures~\ref{fig:visual-residual}--\ref{fig:visual-cost} show which development programs account for the additional-error screen, the eight-input retention counts and the recorded execution times.

\clearpage
\clearpage

\clearpage

\input{rebuttal_checks}
\input{mbpp_transfer}
\input{usaco_transfer}
\input{usaco_third_contest}
\end{document}

%% file: followup.tex
\clearpage
\section{Exploratory follow-ups across generator serving routes}
\label{app:generators}
\subsection{Protocol, timing and reportable analysis}
The follow-ups reuse the fixed 20-task, 120-target panel from Appendix~\ref{app:prospective}; they add generator builds, not tasks or target implementations. Each model has three planned paired builds per task. A pair shares an initial proposal, four construction programs, the task specification, public examples and a common donor/reference witness. The initial generator supplies eight construction inputs. One continuation receives their program/reference execution outcomes; the other is asked to reconsider the same proposal from the specification and construction sources without those new outcomes. Thus ``no new feedback'' still includes the shared witness and source code, not a feedback-free information state.

Each continuation has one model request and a 4,500-token output cap. The generator must be deterministic in its seed. Thirty-one fresh seeded inputs follow the common witness in a frozen 32-slot sequence; the prespecified follow-up endpoint uses its first eight slots. The two arms share deployment seeds and are dispatched in a fixed hash-based order. An unavailable response, malformed generator or generator with no executable output is retained as an unavailable package, not replaced by the shared witness. Invalid and repeated positions consume slots without replacement. Unlike the original C protocol, failed follow-up arms receive no mutation fallback; these results must not be pooled with original C scores.

Grok requests use \texttt{grok-4.6} and successful replies report \texttt{grok-4.6-build}. Terra and Sol replies report \texttt{gpt-5.6-terra} and \texttt{gpt-5.6-sol}, with medium reasoning. These are recorded serving identities; immutable upstream weight revisions are not attested. Terra and Sol use the same paired prompts, construction material, seeds, output limits and target panel. Grok shares those evaluation objects but uses different serving/request semantics. Historical Luna eight-slot prefixes have a different construction protocol. The experiment therefore does not support a controlled four-model ranking or independent-family generalization.

\paragraph{Staged exploration.}
Grok generation was interrupted by service failures and resumed for precommitted, unissued cells. Some target outcomes had been observed before the later phase; later generator prompts still excluded them. Six failed requests were not retried. Terra/Sol first ran a four-task, two-build pilot on HE18, HE54, HE105 and HE122. The full-panel extension was authorized after these pilot results were observed: each model reuses eight pilot pairs and adds 52, giving 16 reused and 104 new pairs in total. All newly generated Terra/Sol packages were sealed before their new target scoring. The old pilot and historical target results were already exposed. Neither follow-up is described as prospective confirmation, and the pilot is not counted as an independent replication of the extension.

\paragraph{Oracle alignment and failure accounting.}
A credited detection requires both an actual rejection by the frozen comparator and specification-supported error semantics. A comparator match is not a detection even if an exact-value semantic check disagrees within numerical tolerance. The initial Grok analysis omitted this conjunction; only the corrected oracle-aligned version is reported here, consistently for both arms and historical controls. Superseded outputs remain archived and do not change the original manuscript's scores. Before new Terra/Sol target scoring, a syntax-invalid Terra HE74 repeat-2 no-new-feedback package exposed a separate qualification issue: a failed generator could inherit the common witness. The derived scoring view enforces the original failure rule by treating that entire package as \unk. Its source and input sequence were not repaired or resampled. The gate affects no earlier Grok or pilot package.

\input{generated/followup_summary.tex}

\FloatBarrier
\subsection{Denominators, uncertainty and per-task results}
Let $[l_{tbr},u_{tbr}]$ denote the eight-slot supported-detection bounds for task $t$, build $b$ and target $r$. A definite supported comparator rejection gives $[1,1]$; an unresolved observation or unavailable package without a definite detection gives $[0,1]$; otherwise the endpoint is $[0,0]$. Averaging over $20\cdot3\cdot6=360$ scheduled cells gives each arm's bounds $[L_a,U_a]$. The reported difference uses the conservative enclosure $[L_F-U_N,U_F-L_N]$. It is not a statistical confidence interval or a claim that every endpoint is attainable under all cross-arm semantic dependencies. For complementation, complete-suite rejects contribute zero, definite passes use the method's detection bound, and unresolved suite status contributes $[0,u_{tbr}]$.

All arms have zero confirmed native-base-plus complementation. Grok's detection comparison includes zero; Terra and Sol have negative finite-panel bounds. These outcomes show no consistent benefit from this particular feedback continuation on the observed panel. They do not quantify a population-level effect of feedback, and their widths do not measure variation across new tasks or new model snapshots. The per-task counts below expose where the aggregate differences arise.

\input{generated/followup_tasks.tex}

\paragraph{Historical context.}
On the same targets, uniformly averaged historical Luna C8 prefixes have supported-detection bounds $[57.50,62.78]\%$, Boundary8 gives $58.33\%$, and SuiteGreedy8 gives $[54.17,57.50]\%$. These are existing packages under the aligned scorer, not new matched Luna experiments. Short historical sequences retain missing slots as unknown. Baseline overlap remains explicit: all-target detections include faults already rejected by the complete suite.

\paragraph{Requests and cost scope.}
The Grok campaign records 218 requests, 212 successful replies and 1,887,538 reported tokens; this includes semantic-audit work and qualification, so it is not a like-for-like generation-cost denominator. Usage for six failed requests is unknown. Each Terra/Sol campaign has 182 successful requests including qualification: 25 in the pilot and 157 in the extension. Cumulative reported tokens are 844,970 for Terra and 1,025,747 for Sol; the newly generated extension alone accounts for 1,621,998 tokens combined. Equal request caps and scheduled input counts do not equate actual compute, latency or total construction cost.

\subsection{A local coverage loss and semantic sensitivities}
\paragraph{Prime-length coverage after feedback.}
HE82 asks whether a string's length is prime. In Terra repeats 1 and 2, all eight feedback-arm inputs have length five. The paired no-new-feedback sequences also reach lengths such as 2, 4, 6, 13, 15, 67 and 81. Across those two builds, feedback loses six target--build detections, contributing $-6/360=-1.67$ pp to the full-panel contrast. One saved witness is \texttt{aa}: length two is prime, the reference returns \texttt{True}, and the target returns \texttt{False}. This is an inspectable loss of deployment coverage after a particular revision, not proof that feedback generally narrows useful exploration.

Terra has strictly lower feedback bounds on four tasks and higher bounds on one; Sol has lower bounds on two and higher on one. In a post hoc leave-HE82-out check, the remaining 19-task contrasts are $[-5.56,-0.29]$ pp for Terra and $[-0.88,0.00]$ pp for Sol. Sol's strictly negative full-panel bound thus depends on HE82. The omission analysis does not replace the fixed-panel result or turn its other 19 tasks into a new confirmatory sample. Data-only arithmetic checks corroborate the eight archived cross-arm HE82 discrepancy witnesses; they do not constitute independent human certification.

\paragraph{Date-format dependence.}
The primary semantic card interprets \texttt{mm-dd-yyyy} as fixed-width month and day fields. The HE124/130 witness in Table~\ref{tab:witnesses} depends on that width rule. A separate post hoc audit identifies six Grok/historical-prefix slot observations on four targets whose error credit depends only on zero padding; withholding certainty for these observations is a semantic-policy sensitivity, not evidence that the relaxed interpretation is correct. Appendix~\ref{app:prospective} reports the separate 32-slot analysis that omits HE124. Date errors involving an unsupported year restriction, such as the \texttt{12-09-8842} witness in Section~\ref{sec:mechanisms}, are distinct from the padding dispute.

\paragraph{Output-type sensitivity is not a generated-input increment.}
A post hoc audit of the 8,694 archived survivor slots finds 72 literal return-annotation discrepancies on two implementations: 30 HE4 observations return an integer where \texttt{float} is annotated, and 42 HE25 observations return floating-point elements where \texttt{List[int]} is annotated. All flagged values equal the archived references numerically. Allowing integer-to-float compatibility removes the former; the latter is an annotation-level distinction, not a primary value-level detection. Missing annotations and unavailable observations remain unassessed.

For HE25, the original suite already contains input 57, expecting \texttt{[3,19]}; the archived target returns \texttt{[3,19.0]}. Ordinary value equality passes, while an element-type check rejects. Changing the oracle on an existing suite input can therefore expose this discrepancy without generating a new input. Any type-sensitive comparison must apply the same oracle to the complete-suite control before attributing additional value to generated tests. We retain the original primary labels. This selected-panel sensitivity strengthens the requirement to separate input-generation value from comparator changes.

\paragraph{Replay.}
The analysis command in Appendix~\ref{app:reproduction} recomputes the per-task results, pilot overlap and HE82 sensitivity from recorded outcomes. It preserves the original specification judgments.

%% file: generated/followup_summary.tex
\begin{table}[h]\centering\small
\caption{Exploratory eight-slot generator follow-ups on the same 20 tasks and 120 targets. Each arm has 60 planned packages and 360 target--build cells. Detection/complementation are percentages; $\Delta$ is feedback minus no-new-feedback in percentage points. Brackets are conservative finite-panel identification bounds, not confidence intervals. Terra/Sol use the matched continuation protocol; Grok is archived context with different serving semantics.}
\label{tab:generator-results}
\begin{tabular}{llrrr}\toprule
Route & Arm (usable/60) & Supported detection & Beyond-suite support & Detection $\Delta$ (pp)\\\midrule
Grok & Feedback (59) & [59.72, 61.67] & [0.00, 1.11] & [-2.78, +3.33]\\
Grok & No new feedback (58) & [58.33, 62.50] & [0.00, 1.39] & ---\\
\midrule
Terra & Feedback (60) & [55.28, 55.56] & [0.00, 0.28] & [-6.94, -1.94]\\
Terra & No new feedback (59) & [57.50, 62.22] & [0.00, 3.33] & ---\\
\midrule
Sol & Feedback (60) & [58.89, 59.17] & [0.00, 0.00] & [-1.39, -0.56]\\
Sol & No new feedback (60) & [59.72, 60.28] & [0.00, 0.28] & ---\\
\bottomrule\end{tabular}\end{table}

%% file: generated/followup_tasks.tex
\begin{table}[h]\centering\small
\caption{Per-task detection counts as lower--upper numerators out of 18 planned target--build cells per arm. F: feedback; N: no new feedback. A range preserves uncertain labels or unavailable packages. Each column sums to its 360-cell aggregate; tasks, rather than cells, delimit generalization.}
\label{tab:generator-tasks}
\begin{tabular}{rrrrrrr}\toprule
HumanEval & Grok F & Grok N & Terra F & Terra N & Sol F & Sol N\\\midrule
0 & 9 & 7 & 8 & 8 & 7 & 7\\
15 & 6 & 6 & 6--7 & 6--15 & 6 & 6--7\\
18 & 6 & 6 & 6 & 6 & 6 & 6\\
24 & 12 & 12 & 12 & 12 & 12 & 12\\
25 & 3 & 3 & 3 & 3 & 3 & 3\\
54 & 15 & 15 & 14 & 15 & 15 & 15\\
59 & 12 & 12 & 10 & 9 & 11 & 12\\
71 & 15 & 10--16 & 15 & 15 & 15 & 15\\
74 & 7 & 8 & 6 & 5--11 & 6 & 6\\
78 & 9--10 & 8--11 & 9 & 9--11 & 8--9 & 9--10\\
79 & 4--10 & 4--10 & 6 & 6 & 6 & 6\\
82 & 12 & 13 & 5 & 11 & 9 & 11\\
87 & 18 & 18 & 18 & 18 & 18 & 18\\
101 & 6 & 6 & 6 & 6 & 6 & 6\\
105 & 15 & 15 & 14 & 15 & 15 & 15\\
107 & 12 & 12 & 12 & 12 & 12 & 12\\
114 & 15 & 15 & 15 & 15 & 15 & 15\\
122 & 18 & 18 & 18 & 18 & 18 & 18\\
124 & 15 & 16 & 10 & 12 & 18 & 17\\
136 & 6 & 6 & 6 & 6 & 6 & 6\\
\midrule Total / 360 & 215--222 & 210--225 & 199--200 & 207--224 & 212--213 & 215--217\\\bottomrule\end{tabular}\end{table}

%% file: rebuttal_checks.tex
\clearpage
\section{Additional checks on the HumanEval comparison}
\label{app:rebuttal}
The new benchmark experiment is in Appendix~\ref{app:mbpp-transfer}. Here we revisit four questions about the original HumanEval results: can the reported errors be reproduced, do three builds catch the same programs, what changed when the date generator was revised, and how does the published EvalPlus reducer compare? The following checks reuse the original targets and require no new model responses.

\subsection{Re-executing the central examples}
We retrieved the archived target sources and original and expanded references, checked their identities, and ran them in isolated, network-disabled, read-only containers. Table~\ref{tab:rebuttal-witnesses} reports the outputs. The HE12 target is an archived Mistral program; the other rows are CodeLlama programs. HE12 passes the original tests and matches the expanded reference on all 936 archived base-plus inputs. HE124/145 disagrees on exactly 4 of 1,001 such inputs, reproducing the sparsity calculation in Section~\ref{sec:mechanisms}. HE124/123 still exhibits a disagreement between the references on the displayed input; its suite-policy rejection must not be treated as an agreed-reference semantic result. HE54/198 lowercases its inputs, producing the shown discrepancy. These are targeted execution and specification checks, not independent human certification of every label.

\begin{table}[h]
\centering\small
\caption{Fresh witness outputs from archived programs. ``Original'' and ``Expanded'' refer to the two reference implementations.}
\label{tab:rebuttal-witnesses}
\begin{tabular}{lllll}\toprule
Target & Input & Target output & Original & Expanded\\\midrule
HE12/1 & \texttt{[""]} & \texttt{None} & \texttt{""} & \texttt{""}\\
HE124/145 & \texttt{12-09-8842} & False & True & True\\
HE124/123 & \texttt{04-012-2003} & True & True & False\\
HE54/198 & \texttt{ABC}, \texttt{abc} & True & False & False\\\bottomrule
\end{tabular}
\end{table}

\subsection{Three builds on the same six targets}
Table~\ref{tab:rebuttal-builds} restores the original support rather than substituting the different programs in the repetition study. The entries are an archival extraction checked against input-level records. The two unresolved targets in C/1 are the date programs; seven of its eight original slots are invalid or unresolved. A fresh generator check reproduced the retained nested argument arrays for those slots, but does not retroactively replace the historical labels.

\begin{table}[h]\centering\small
\caption{Eight-input tests on the same six CodeLlama programs. D denotes a detection under the original suite policy, M a completed test that missed the program, and ? an unresolved outcome. HE124/123 depends on the date-format convention in Appendix~\ref{app:compression}.}
\label{tab:rebuttal-builds}
\begin{tabular}{lccccc}\toprule
Program & Build 0 & Build 1 & Build 2 & Random8 & Greedy8\\\midrule
HE54/198 & M & M & M & M & M\\
HE105/174 & D & D & D & D & D\\
HE122/3 & D & D & D & D & D\\
HE122/150 & D & D & D & D & D\\
HE124/145 & D & ? & D & M & M\\
HE124/123 & D & ? & D & M & D\\
\midrule
Definite detections & 5 & 3 & 5 & 3 & 4\\
Task-average retention (\%) & 75 & 50--75 & 75 & 50 & 62.5\\\bottomrule
\end{tabular}
\end{table}

\subsection{Initial and revised date samplers under matched seeds}
For each build we reused the shared witness and the seven original migration seeds, keeping the eight-slot budget. Invalid outputs consume slots; no replacement seeds were searched. The final generated prefixes match the archived prefixes, including the raw invalid arrays in build 1. The primary comparison uses the required \texttt{G(seed)} interface. A separate diagnostic for build 0 calls the initial sampler's existing \texttt{generate(seed)} function without changing its code or seeds.

\begin{table}[h]
\centering\small
\caption{Matched-seed checks for the supported year-range error in HE124/145. The adapter diagnostic is not the original policy.}
\label{tab:rebuttal-seeds}
\begin{tabularx}{\linewidth}{@{}lXX@{}}\toprule
Build & Raw initial sampler & Revised sampler\\\midrule
0 & Required \texttt{G} missing; entry-only diagnostic hits slot 7 & Hits slot 7\\
1 & Invalid argument batches & Invalid argument batches\\
2 & No hit within eight slots & Hits slot 3\\\bottomrule
\end{tabularx}
\end{table}

The first build therefore separates interface repair from the presence of a useful sampling strategy. The third build shows a local change in short-budget detection after revision. Neither establishes a uniform benefit, nor isolates execution feedback from stochastic revision. The comparison made 35 valid target-input calls; missing or invalid inputs remain explicit.

\subsection{How does the published EvalPlus reducer compare?}
Both methods caught the same five of six programs. Our generated tests used eight inputs on each task. The published reducer used between eight and 27. To make this comparison, we ran the released EvalPlus reduction procedure on the same tasks \citep{liu2023evalplus}.\footnote{We used the \href{https://github.com/evalplus/evalplus/tree/26d6d00bb1fd0fa37f39c99d5290da67891d1c5e/tools/tsr}{released EvalPlus test-suite reduction implementation} at the linked revision.} Its greedy set-cover functions select plus inputs separately for reference branch coverage, mutant kills and construction-program kills, then take their union while retaining all base inputs. We used the study's frozen task data and four preselected CodeGen construction programs per task. One HE54 constructor raises a loading error and is excluded from the kill requirements, leaving 15 usable constructors. Mutation generation with \texttt{mutmut 2.1.0} produces 91 mutants across the four tasks. The selection process receives no CodeLlama source or outcomes; selected input IDs and their hash are saved before evaluating the six targets.

Table~\ref{tab:rebuttal-reducer} reports the combined procedure. Coverage-only, mutation-only and sample-kill-only selections retain 3/6, 5/6 and 1/6 targets respectively; the combined selection retains 5/6, with 75\% task-macro and 83.33\% target-micro retention. The omitted target is HE54/198 for both the combined reducer and C/0. All defined requirements are covered by the selected inputs, and replaying the pinned greedy functions reproduces every selected set.

\begin{table}[h]
\centering\small
\caption{Combined EvalPlus reduction on the original four-task support. Input counts include all base inputs. C/0 uses eight inputs per task.}
\label{tab:rebuttal-reducer}
\begin{tabular}{lrrrr}\toprule
Task & Suite-rejected targets & C/0 retained & Reducer retained & Reducer inputs\\\midrule
HE54 & 1 & 0 & 0 & 9\\
HE105 & 1 & 1 & 1 & 14\\
HE122 & 2 & 2 & 2 & 8\\
HE124 & 2 & 2 & 2 & 27\\\bottomrule
\end{tabular}
\end{table}

This comparison instantiates the published three-signal recipe on our fixed construction pool. It does not reproduce the original paper's full benchmark or broader model-sample corpus. The reducer's natural budget differs from eight inputs, so the input counts accompany the detection results. Equal observed retention here does not establish general superiority or an end-to-end cost advantage. The reducer check in Appendix~\ref{app:reproduction} verifies the selected inputs and outcomes on each target. Appendix~\ref{app:human-controls} compares the constituent selection rules.

%% file: mbpp_transfer.tex
\clearpage
\section{Transfer to MBPP+}
\label{app:mbpp-transfer}
We asked whether the procedure developed on HumanEval could evaluate generated tests on different Python tasks. MBPP+ adds tests to the Mostly Basic Programming Problems benchmark \citep{austin2021programsynthesis}. Before target evaluation we fixed 20 tasks outside our development set from \href{https://github.com/evalplus/mbppplus_release/releases/tag/v0.2.0}{MBPP+ v0.2.0} and six held-out implementations per task. For each task, GPT-5.6 Luna wrote a test generator, received execution feedback from four archived CodeGen-16B programs, and revised its generator once, following Section~\ref{sec:design}. We removed near-duplicate programs and froze the input order before evaluating the InCoder-6B targets. Both program sets came from the CodeT archives \citep{chen2023codet}. All 20 builds passed the original acceptance check.

\begin{figure}[H]
\centering
\includegraphics[width=\linewidth]{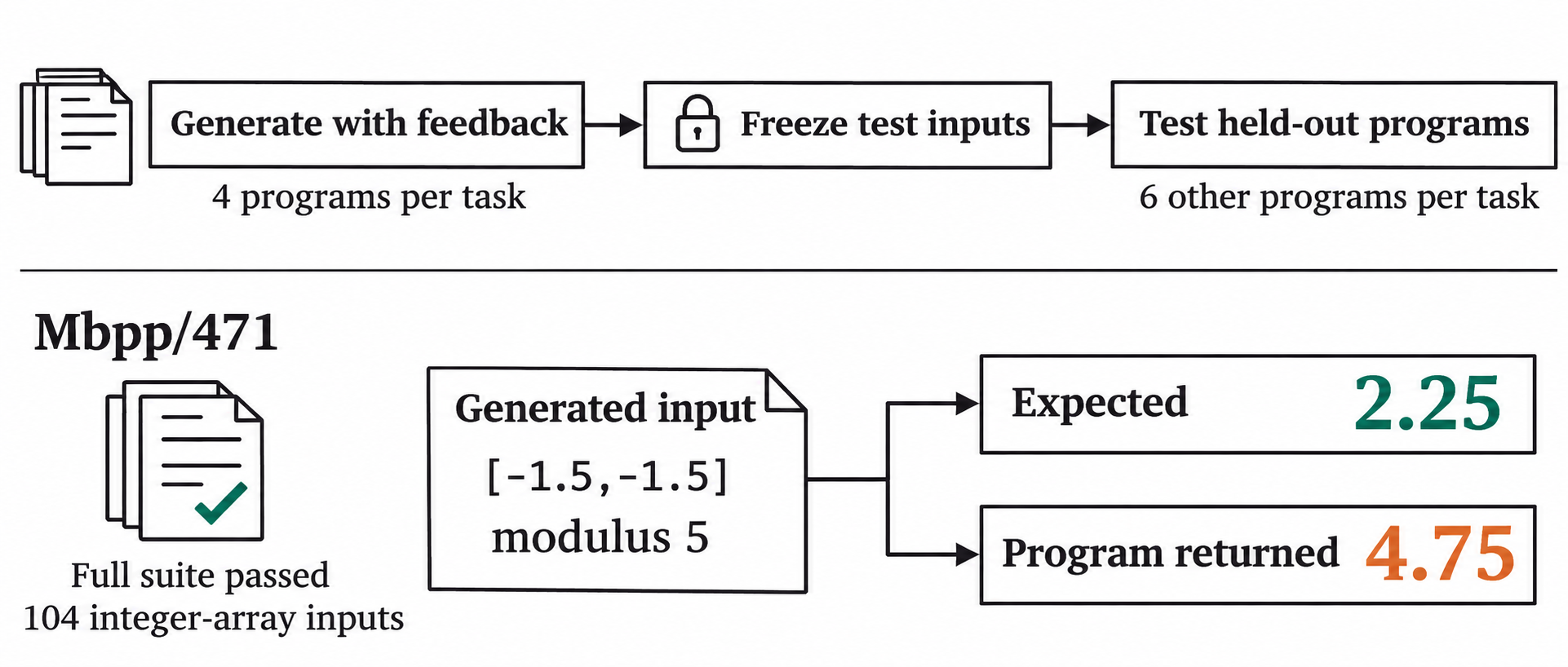}
\caption{\textbf{From test generation to a missed error on MBPP+.} The top row shows the procedure used on all 20 tasks. The bottom row shows the generated input at slot 19 on Mbpp/471. The product of the two fractional values is 2.25, so taking its remainder modulo 5 gives 2.25.}
\label{fig:mbpp-transfer}
\end{figure}

\paragraph{Can generated tests find a missed error?}
C32 checks up to 32 input slots for errors missed by the complete EvalPlus suite. The suite passed 22 of 120 targets, rejected 95, and left three unresolved. C32 found one verified additional error among the 120 targets. Allowing for unresolved outcomes gives a possible total of one to four. Figure~\ref{fig:mbpp-transfer} shows the missed error. The task allows fractional values and asks for the remainder after multiplying all the elements. The target takes a remainder after each multiplication. On rerun it again passed the full suite and returned 4.75 on the generated input, while both reference programs returned 2.25. A separate AI-assisted review checked the case against the full task contract, and exact arithmetic confirmed the discrepancy.

\paragraph{Can eight inputs keep the full suite's detections?}
We compared C8 with Greedy8 and Random8 using the same eight-input budget and the pinned EvalPlus v0.3.1 comparator. All three detected the sole confirmed target that passed the original MBPP tests and failed the complete suite. Six other targets had unresolved eligibility. The experiment demonstrates the workflow on a second benchmark and establishes one additional detection on this panel. This first panel had too few eligible tasks to assess an advantage.

\clearpage
\subsection{Reusing the frozen tests on two more sets of programs}
\label{app:mbpp-extension}
\textbf{Would the same test expose the same omission twice?} After finding the fractional-input error, we fixed that input and all test choices before opening a second set of target outcomes. We used the CodeT archive labelled \texttt{davinci002} on the same 20 tasks. We took one source per distinct code-similarity group, excluding groups containing a reference, an original target, or a program considered for construction. This left 1,042 implementations. For the multiplication task alone there were 44. Of the 15 that passed all 104 suite inputs, six returned 4.75 instead of 2.25 on the fixed input. All six reproduced both outcomes in fresh containers. This is recurrence of one coverage gap across six additional implementations. The input was chosen after the first panel, so this check does not estimate the discovery rate on other tasks.

\begin{table}[h]
\centering\small
\caption{Eight-input retention on MBPP+. Eligibility requires passing the original MBPP assertions and failing the full MBPP+ suite. Ranges give the lowest and highest possible numbers of detections among definitely eligible programs, allowing for unresolved test executions. Task means give each eligible task equal weight.}
\label{tab:mbpp-extension}
\begin{tabular}{lrrrrr}\toprule
Target programs & Screened & Eligible (tasks) & Generated & Greedy & Random\\\midrule
Original InCoder archive & 120 & 1 (1) & 1 & 1 & 1\\
Second CodeT archive & 1,042 & 93 (15) & 69--73 & 57--60 & 41--44\\
Fresh Luna solutions & 20 & 3 (3) & 2 & 2 & 1\\\midrule
Second archive, program mean (\%) & & & 74.2--78.5 & 61.3--64.5 & 44.1--47.3\\
Second archive, task mean (\%) & & & 67.8--73.7 & 46.5--51.5 & 29.3--34.3\\\bottomrule
\end{tabular}
\end{table}

\textbf{What happens to the eight-input comparison?} We screened all 1,042 sources with the original assertions. We ran the full suite on original passes and unresolved cases, and on every multiplication-task source. We scored all three frozen methods on definite or possible eligible targets. Among the 93 definitely eligible programs, the paired task-average difference for generated minus greedy was $+16.3$ to $+27.2$ percentage points. Including the 16 programs with uncertain eligibility gives $+15.0$ to $+28.6$ points. Five tasks had a strictly positive lower bound; on four of those tasks only one program qualified. The lower bound on the fixed-panel task difference stayed positive when any one task was omitted. Across 20,000 whole-task bootstrap draws, the 95\% interval was $-13.9$ to $+55.0$ points (generated minus random: $+5.8$ to $+68.3$). The primary greedy comparison does not meet our prespecified stability criterion. Variation across tasks matters even when many programs are available.

\textbf{What happens on code generated now?} We asked GPT-5.6-Luna for one solution per task in fresh contexts, supplying the task, signature and input contract without reference code or execution feedback. We kept every first response. Of the 20 solutions, 19 passed the original examples and 16 passed the full suite. The frozen 32-slot tests found no confirmed additional error among those 16. One suite-passing solution overlapped a previously checked source group; excluding it leaves 19 solutions, 15 full-suite passes and the same three eligible programs. Generated and greedy each caught two, random one. The test author and solver share a model identity in this small check. These observations do not separate model capability, task difficulty and source selection.

\textbf{Can another paper's tests be evaluated this way?} We applied both checks to MBPP tests released by CodeT \citep{chen2023codet}. From each of the first 32 completions per task we took at most one literal function call and independently checked its inputs and expected answer. On the original 120 programs (22 full-suite passes), the sole candidate was an average returned as $1$ rather than $1.0$. A rerun and independent specification check accepted both answers. Three programs remained unresolved. On the second archive, the first eight slots retained two of 93 known failures. Only 20 of the 160 early slots supplied contract-valid inputs under this adapter. This retrospective application tests whether others' inputs can be audited. The extraction rule limits comparisons between generators.

\clearpage
\subsection{Which tasks account for the retention difference?}
\label{app:mbpp-task-counts}
Table~\ref{tab:mbpp-task-counts} shows all 20 tasks in the second archive, including the five with no definitely eligible program. Eligibility requires passing the original assertions and failing the full MBPP+ suite. Each method used the same eight input slots for every eligible implementation of a task.

\begin{table}[h]\centering\small
\caption{Retention by task in the second MBPP+ archive. The last three columns count detections among definitely eligible programs. A range includes unresolved executions. A dash means there was no eligible program on which to compare methods.}
\label{tab:mbpp-task-counts}
\begin{tabular}{rlrrrrr}\toprule
ID & Task & Screened & Eligible & Generated & Greedy & Random\\\midrule
224 & Count set bits & 16 & 0 & --- & --- & ---\\
256 & Count primes & 76 & 7 & 0--1 & 0 & 0\\
274 & Even-index binomial sum & 71 & 21 & 21 & 21 & 21\\
420 & Sum cubes of even numbers & 65 & 1 & 1 & 0 & 0\\
422 & Average of cubes & 48 & 1 & 0 & 1 & 0\\
453 & Sum even factors & 69 & 0 & --- & --- & ---\\
456 & Reverse strings & 25 & 0 & --- & --- & ---\\
460 & First item of each sublist & 23 & 1 & 1 & 0 & 0\\
471 & Product modulo a divisor & 44 & 6 & 1 & 2 & 2\\
479 & First digit & 44 & 1 & 1 & 1 & 0\\
578 & Interleave three lists & 37 & 1 & 1 & 0 & 0\\
583 & Catalan number & 50 & 3 & 3 & 3 & 3\\
589 & Squares in a range & 84 & 16 & 16 & 16 & 13\\
635 & Sort a list & 35 & 0 & --- & --- & ---\\
739 & Index of a triangular number & 97 & 4 & 1--4 & 1--4 & 1--4\\
759 & Recognize a decimal string & 77 & 28 & 21 & 11 & 0\\
770 & Sum fourth powers & 75 & 1 & 0 & 0 & 0\\
777 & Sum non-repeated elements & 56 & 1 & 1 & 0 & 0\\
778 & Group consecutive duplicates & 31 & 0 & --- & --- & ---\\
786 & Right insertion point & 19 & 1 & 1 & 1 & 1\\
\midrule
 & All tasks & 1,042 & 93 & 69--73 & 57--60 & 41--44\\\bottomrule
\end{tabular}
\end{table}

The largest count difference came from task 759. Omitting it leaves 65 eligible programs and 48 definite detections for generation versus 46 for greedy selection. On four other tasks (420, 460, 578 and 777), generation caught the sole eligible program and greedy selection missed it. The reverse occurred on task 422. On task 471, the fractional input at slot 19 identified an omission beyond the full suite, while the first eight generated inputs retained fewer known failures than greedy selection. The two comparisons concern different inputs and different programs.

\clearpage
\subsection{Which programs and inputs distinguish the eight-input methods?}
\label{app:mbpp-paired-detail}
A difference in detection counts can hide programs caught by only one method. Table~\ref{tab:mbpp-paired-detail} pairs the two outcomes for each of the same 93 eligible programs. Both methods definitely detected 54 programs. A further 15 were detected only by generation and three only by greedy selection among pairs with two resolved outcomes.

\begin{table}[h]\centering\small
\caption{Paired outcomes on the second archive. Each cell counts programs. A miss means none of the eight slots detected the program and its recorded outcome was resolved.}
\label{tab:mbpp-paired-detail}
\begin{tabular}{lrrrr}\toprule
 & \multicolumn{3}{c}{Greedy selection} & \\
\cmidrule(lr){2-4}
Generated tests & Detected & Missed & Unresolved & Total\\\midrule
Detected & 54 & 15 & 0 & 69\\
Missed & 3 & 17 & 0 & 20\\
Unresolved & 0 & 1 & 3 & 4\\
\midrule
Total & 57 & 33 & 3 & 93\\\bottomrule
\end{tabular}
\end{table}

\paragraph{A closer look at the decimal-string task.}
Of 28 eligible programs on task 759, the generated tests detected 21 and greedy selection detected 11. Ten programs were detected by both, eleven by generation alone, one by greedy selection alone and six by neither. Table~\ref{tab:mbpp-decimal-inputs} lists every generated input in its frozen order. The first string with a leading space exposed ten programs that earlier inputs had missed. The later string with a leading space detected the same fifteen programs as the first.

\begin{table}[h]\centering\small
\caption{Generated inputs on task 759. The visible space symbol marks a single leading space. Both archived references agreed on each answer. The last column counts programs first detected at that slot. Counts use the benchmark's comparator.}
\label{tab:mbpp-decimal-inputs}
\begin{tabular}{rlcrr}\toprule
Slot & Input string & Reference answer & Detected & First detected\\\midrule
1 & \texttt{123.11} & True & 0 & 0\\
2 & \texttt{435603.43.2} & False & 1 & 1\\
3 & \texttt{453545.564} & False & 0 & 0\\
4 & \texttt{59064959} & True & 10 & 10\\
5 & \texttt{268704.31} & True & 0 & 0\\
6 & \texttt{\textvisiblespace{}991209.35} & False & 15 & 10\\
7 & \texttt{161427e2} & False & 12 & 0\\
8 & \texttt{\textvisiblespace{}344213.28} & False & 15 & 0\\
\midrule
\multicolumn{3}{l}{Distinct programs detected} & \multicolumn{2}{c}{21}\\\bottomrule
\end{tabular}
\end{table}

\clearpage
\subsection{How many external test proposals could we use?}
\label{app:codet-detail}
We used the archived MBPP tests released with CodeT as a source of candidate inputs. For each task, we kept the original completion order and extracted at most one direct function call per completion. Calls had to use literal positional arguments. We retained duplicates, counted unusable slots against the budget and computed expected answers with the task references. This retrospective analysis evaluates the extracted inputs on the frozen programs. It does not evaluate CodeT's solution-ranking algorithm.

\begin{table}[h]\centering\small
\caption{Input availability across the same 20 tasks. The eight-slot prefix is contained in the 32-slot prefix. A usable input passed the argument and task checks and could be evaluated with the references.}
\label{tab:codet-input-availability}
\begin{tabular}{lrr}\toprule
 & First 8 per task & First 32 per task\\\midrule
Completion slots & 160 & 640\\
Literal calls extracted & 21 & 84\\
Usable inputs & 20 & 76\\
Tasks with at least one usable input & 11 & 18\\
\bottomrule
\end{tabular}
\end{table}

\paragraph{A program that kept its passing verdict.}
Task 422 asks for the average of the cubes of the first $n$ natural numbers. At $n=1$ the average is $1^3/1=1$. The input at slot 14 produced the only candidate for a new error on the original panel. On a separate execution the program again passed the full suite and returned the integer 1, while both references returned the floating-point value 1.0. The task accepts the value in either form. This left zero confirmed additional errors on the 120 programs, with up to three possible because their suite outcomes remained unresolved.

\paragraph{What the eight-slot comparison measures.}
On the second archive, the extracted inputs retained two of the 93 definitely eligible programs, one on task 471 and one on task 739. Only eleven of the twenty tasks had a usable input in the first eight slots. Of 160 slots, 139 supplied no extractable call and one additional call failed qualification. The resulting count reflects both the extraction rule and the tests it admitted. A comparison of generators would also have to account for these differences in available inputs.

\clearpage
\subsection{How the three MBPP+ panels were screened}
\label{app:mbpp-screening}
A program can fail many tests without being eligible for the eight-input comparison. This endpoint asks whether a small set of inputs can preserve a failure that the original MBPP examples missed. A program must therefore pass the original assertions and fail the full suite. Table~\ref{tab:mbpp-screen} follows the programs through both decisions.

\begin{table}[h]\centering\small
\caption{Joint screening outcomes. Each program appears in exactly one row per panel. The eligible row is the same population used in Table~\ref{tab:mbpp-extension}.}
\label{tab:mbpp-screen}
\begin{tabular}{llrrr}\toprule
Original assertions & Full suite & InCoder & Second archive & Fresh Luna\\\midrule
Pass & Pass & 22 & 285 & 16\\
Pass & Reject & 1 & 93 & 3\\
Pass & Unknown & 0 & 14 & 0\\
Reject & Reject & 91 & 23 & 1\\
Reject & Not run & 0 & 624 & 0\\
Unknown & Pass & 0 & 1 & 0\\
Unknown & Reject & 3 & 1 & 0\\
Unknown & Unknown & 3 & 1 & 0\\
\midrule
 & Total & 120 & 1,042 & 20\\\bottomrule
\end{tabular}
\end{table}

On the second archive, failure on an original assertion already rules out eligibility. We skipped the full suite for these programs except on the multiplication task, where we evaluated all 44 sources to measure recurrence of the fractional-input error. This accounts for the 624 programs recorded as not run. The 16 uncertain eligibility outcomes consist of 14 original passes with unresolved full suites, one unresolved original with a full-suite rejection, and one program unresolved on both. The remaining original-unknown program passed the full suite and is ineligible.

\paragraph{Newly generated solutions.}
For each task, Luna received its description, function signature and input contract in a fresh context. We kept its first response. It had no access to reference implementations, test outcomes or feedback. Table~\ref{tab:luna-eligible} shows exactly which errors account for the apparent tie on the three eligible solutions. One of the sixteen fresh solutions that passed the full suite belonged to a previously examined code-similarity group. Removing it leaves all three eligible solutions and their outcomes unchanged.

\begin{table}[h]\centering\small
\caption{The three eligible fresh Luna solutions. D means detected and M means missed under the same eight-slot budget.}
\label{tab:luna-eligible}
\begin{tabular}{lccc}\toprule
MBPP+ task & Generated & Greedy & Random\\\midrule
589 & D & D & M\\
739 & D & D & D\\
759 & M & M & M\\
\bottomrule\end{tabular}
\end{table}

\clearpage
\subsection{Adapting test construction to MBPP+}
\label{app:transfer-design}
We kept the separation between programs that guide test generation and programs that measure its value. MBPP+ required its own input types, function interfaces and rules for comparing answers. Table~\ref{tab:transfer-design} specifies what another benchmark author would need to choose before seeing results.

\begin{table}[h]\centering\small
\caption{Design of the initial transfer study. The first eight frozen slots serve the retention comparison. The full 32-slot sequence serves the search for additional errors.}
\label{tab:transfer-design}
\begin{tabularx}{\linewidth}{@{}P{.20\linewidth}X@{}}\toprule
Decision & Implementation on MBPP+\\\midrule
Task selection & Fix 20 tasks outside project development, after checking program availability, supported interfaces and potential overlap with HumanEval task specifications. Public benchmark exposure during training remains unknown.\\
Program separation & Obtain construction feedback from four archived CodeGen-16B programs per task. Reserve six InCoder-6B programs per task, excluding previously used and near-duplicate source groups.\\
Test construction & Use one build per task. Start with a legal disagreement, allow one revision after eight construction inputs, and check the revision on eight inputs. All 20 builds passed acceptance.\\
Input order & Freeze the initial witness and 31 subsequent slots before testing the targets. Invalid or duplicate positions consume budget. The greedy control can use construction failures to choose suite inputs.\\
Scoring & For eight-slot retention, apply the same pinned MBPP+ comparator to generated, greedy and random inputs. For a candidate additional error, check the input contract, both references and the task requirement before crediting a failure.\\\bottomrule
\end{tabularx}
\end{table}

\paragraph{Why the input contract matters.}
In the initial review of task 471, the short description and examples left the admissibility of fractional inputs unclear. The published MBPP+ contract explicitly accepts integer and floating-point array elements. With that contract, the two reference outputs, the arithmetic and the isolated rerun all support the same verdict. The claim concerns this stated input domain. An integer-only version of the task would require a different judgment.

\paragraph{Work required on the initial panel.}
The study recorded 20 initial generator requests, 20 revisions, 20 reviews of the proposed slots, and two reviews of the disputed multiplication case. These 62 requests accounted for 253,810 input tokens and 64,361 output tokens. The execution stage recorded 2,142 isolated container launches. These counts describe the initial 20-task study. They exclude the later archive extension and the fresh-solver check. They quantify different resources and should not be added into a single cost figure.

\clearpage
\section{Additional controls on the HumanEval retention results}
\label{app:human-controls}
\paragraph{Which selection signal preserved the six original failures?}
The EvalPlus reducer in Appendix~\ref{app:rebuttal} retains the base inputs and chooses additional tests for three purposes. A branch test exercises a path in the reference program. A mutant test distinguishes the reference from a deliberately modified version. A construction-failure test exposes an error in a program available during selection. We fixed these selections before applying them to the six CodeLlama targets. The variants have different natural budgets.

\begin{table}[h]\centering\small
\caption{Inputs selected per task, including all base inputs, and detections on the original six programs. Each constituent selection uses just the named signal.}
\label{tab:reducer-components}
\begin{tabular}{lrrrrc}\toprule
Selection signal & HE54 & HE105 & HE122 & HE124 & Detected\\\midrule
Branch coverage & 7 & 14 & 6 & 22 & 3/6\\
Mutant detection & 8 & 6 & 6 & 25 & 5/6\\
Construction failures & 8 & 6 & 6 & 18 & 1/6\\
Union of all three & 9 & 14 & 8 & 27 & 5/6\\
\bottomrule\end{tabular}
\end{table}

The mutant-based selection and the combined selection both detected five programs. Covering the observed construction failures alone detected one. All three selectors could meet their construction requirements, yet their target detections differed. The four tasks were selected for this comparison because the original six targets failed the full suite.

\paragraph{Do separately constructed tests repeat on other programs?}
We examined the remaining 27 programs that passed the original HumanEval tests, separately from the original six-target comparison. Five failed the full suite, and three met the prespecified sparse-error criterion: a supported witness, a resolved input matrix and at most one percent of suite inputs exposing the failure. Table~\ref{tab:other-repeats} retains the two remaining targets so that the denominator and semantic uncertainty are visible.

\begin{table}[h]\centering\small
\caption{Eight-input results on the five additional suite-rejected programs. The fraction counts failure-revealing suite inputs. D means a specification-supported detection, M a resolved miss, and ? an unresolved result. Unlike Table~\ref{tab:rebuttal-builds}, this comparison requires specification support.}
\label{tab:other-repeats}
\begin{tabular}{llccccc}\toprule
Program & Suite inputs & Build 0 & Build 1 & Build 2 & Random8 & Greedy8\\\midrule
HE0/43 & 6/1006 & D & M & D & M & D\\
HE0/72 & 9/1006 & D & M & D & M & D\\
HE18/39 & 8/1004 & D & M & M & M & D\\
HE101/47 & 286/1006 & M & ? & ? & ? & ?\\
HE124/79 & 132/1001 & D & ? & ? & D & D\\
\bottomrule\end{tabular}
\end{table}

On the three sparse targets (the first three rows), build 0 detected all three, build 1 missed all three, and build 2 detected both HE0 programs but missed HE18. With tasks weighted equally the scores are 100\%, 0\% and 50\%. The random subset missed all three and the greedy subset detected all three. This variation concerns two tasks and does not establish how often a new build will succeed.

\clearpage
\section{Generating inputs or reusing construction examples}
\label{app:reuse-comparison}
Appendices K--N report earlier exploratory comparisons. Each specifies its own targets, baseline and scoring rule; the samples are kept separate from the main panels. The suite subsets in Section~\ref{sec:compressing} come from the benchmark. There is another inexpensive source of tests: the inputs already executed while the agent was building its generator. We compared these inputs with the output of the frozen generator on 128 previously unused Mistral implementations, eight on each of 16 HumanEval tasks. The question here concerns the generator's added value beyond construction examples. It uses a different baseline from the complete-suite omission analysis.

Both methods started with the same failure-revealing input from construction. The generation arm then used its frozen input sequence. The replay arm instead used the inputs recorded during the two eight-input construction checks. We compared the first 17 positions in each arm. One task used the shared fallback procedure; results for the other 15 tasks are reported separately below. The programs under evaluation supplied no new feedback.

\paragraph{The same failures from two different input sources.}
Of the 128 programs, 82 already disagreed with the reference on the common starting input. One outcome was unresolved. The remaining 45 programs agreed on that input and could distinguish the two methods. Both methods caught the same 25 of these 45 programs and passed the same 20. Thus the zero difference coexisted with substantial detection beyond the starting input.

\begin{table}[h]\centering\small
\caption{Paired verdicts on all 128 programs. Counts refer to disagreements with the execution reference. They do not establish how many programs an expanded benchmark suite would pass.}
\begin{tabular}{lllr}\toprule
Starting input & Generated 17 & Replayed 17 & Programs\\\midrule
Mismatch & Detected & Detected & 82\\
Match & Detected & Detected & 25\\
Match & Passed & Passed & 20\\
Unresolved & Unresolved & Unresolved & 1\\\bottomrule
\end{tabular}\end{table}

The primary paired comparison counted an exclusive detection only when the other arm had a resolved pass. Neither arm had such a win on any task. A bootstrap over these observed task differences consequently gives zero in every draw. This sample cannot establish equivalence on new tasks. If the one unresolved program were assigned opposing outcomes, the fixed-panel difference could move by $1/128$ in either direction.
\clearpage
\subsection{Input diversity and overlap by task}
Two methods could yield identical verdicts simply by running the same inputs. We therefore counted distinct inputs in the available 32-slot generated sequence and the 17-slot replay sequence, then compared the sets. The input counts below use different budgets; the verdict comparison in the preceding subsection uses the same 17-slot budget. The shared fallback is marked separately.

\begin{table}[h]\centering\small
\caption{Distinct nonmissing inputs in the two sequences and paired outcomes on each task. The last column counts detections beyond the shared starting input among programs passing it.}
\begin{tabular}{lrrrrr}\toprule
HE task & Gen. distinct & Replay distinct & Shared & Start passes & Caught by both\\\midrule
3 & 25 & 17 & 2 & 3 & 2\\
9 & 27 & 17 & 5 & 4 & 3\\
26 & 32 & 17 & 1 & 2 & 1\\
38 & 32 & 17 & 1 & 0 & 0\\
40 & 26 & 15 & 4 & 3 & 1\\
65 & 20 & 16 & 5 & 1 & 1\\
84 & 31 & 17 & 2 & 0 & 0\\
93 & 32 & 16 & 1 & 2 & 2\\
95 & 23 & 14 & 6 & 6 & 5\\
105 & 21 & 15 & 3 & 8 & 6\\
109 & 30 & 17 & 2 & 3 & 3\\
121 & 32 & 17 & 2 & 4 & 0\\
129 & 32 & 16 & 1 & 0 & 0\\
137 (fallback) & 3 & 3 & 3 & 8 & 1\\
156 & 30 & 15 & 3 & 1 & 0\\
159 & 27 & 17 & 1 & 0 & 0\\\bottomrule
\end{tabular}\end{table}

Even when input strings or argument lists differ, they can exercise the same fault in the available programs. Extending generation to 32 slots still detected the same 25 starting-input passes. Restricting the comparison to the 15 tasks with a retained generator also gave no exclusive gain. A benchmark author evaluating a generator can therefore report both the number of distinct inputs and the programs detected only by those inputs.

\clearpage
\section{Transfer across historical regressions in Black}
Black is a Python code formatter. Here the targets were earlier and repaired versions of its formatting API. This exploratory study used historical public defects; neither pretraining exposure nor the investigators' prior knowledge of the events could be ruled out. We first checked six version pairs from the Black project in the \href{https://github.com/soarsmu/BugsInPy}{BugsInPy collection of Python defects}. Maintainer regression examples distinguished all six. Four events concerned the string-formatting interface, while the other two concerned the environment or command-line interface. Only the four API events entered the comparison.

For each fold we withheld one API event and used the other three for construction. The agent saw its generator and the construction programs' execution results, without access to the held-out versions, repair or maintainer example. We compared three sets of 32 inputs: new samples from the initial generator, new samples under the same seeds after one revision, and replay of the 16 inputs from each construction stage. We later added a revision without the new execution feedback, using the same model-call count and deployment seeds. This last control was chosen after inspecting the first comparison.

\begin{table}[h]\centering\small
\caption{Held-out formatting results. Each cell gives version differences / invalid inputs / unresolved outcomes out of 32 slots. The experimental unit is the held-out event.}
\begin{tabular}{lcccc}\toprule
Event & Initial & Revised & Replay & No new feedback\\\midrule
2 & 0/9/0 & 0/0/0 & 0/5/0 & 0/5/0\\
4 & 0/0/0 & 0/5/0 & 0/1/1 & 0/0/0\\
5 & 0/0/0 & 1/0/0 & 0/0/0 & 0/0/0\\
6 & 0/0/0 & 0/32/0 & 0/16/0 & 0/0/0\\\bottomrule
\end{tabular}\end{table}

The revised generator exposed one version difference on event 5. On event 6, the revised sampler contained a syntax error and all 32 slots were invalid. The replay arm on event 4 had an unresolved comparison. Invalid or unresolved slots consumed budget. These four development folds show a case of transfer and an outright generator failure, with too few independent events to estimate a success rate.

\clearpage
\subsection{What changed in the formatter output?}
The event-5 input was a Python type stub formatted with a line length of 40 and the Python 3.7 target setting. Both versions formatted the input successfully and preserved its parsed syntax tree. The difference lay in a function signature that wrapped across lines. The affected excerpt is shown below.

\begin{center}
\begin{tabular}{ll}\toprule
Earlier version & Repaired version\\\midrule
\texttt{def make(} & \texttt{def make(}\\
\texttt{\quad value: int = ...} & \texttt{\quad value: int = ...,}\\
\texttt{) -> Service: ...} & \texttt{) -> Service: ...}\\\bottomrule
\end{tabular}
\end{center}

The trailing comma on the single parameter is the entire difference in this excerpt. It corresponds to the repair's rule for splitting this signature. Merely checking that the program can be parsed, or that formatting preserves its syntax tree, misses this distinction. The evidence concerns formatting behavior under the specified mode.

\paragraph{Could an independent rule identify these regressions?}
A separate diagnostic applied event-specific rules and generic checks to both versions under 24 input and mode conditions. These rules were supplied for the diagnostic. Their results establish what each rule distinguishes.

\begin{table}[h]\centering\small
\caption{Independent rule checks on the same four events. The short-signature rule for event 5 was tested on separate conditions from the multiline example above.}
\begin{tabular}{lll}\toprule
Event & Independent check & Outcome\\\midrule
2 & Protected text and list formatting & No qualifying rule\\
4 & Syntax preservation & Idempotence already distinguished versions\\
5 & Trailing comma in a short signature & Event-specific rule distinguished versions\\
6 & Accept legal Python 3.7 syntax & Acceptance already distinguished versions\\\bottomrule
\end{tabular}\end{table}

In the successful fold, all 48 initial comparisons on the three construction events agreed. The revising agent received no example of this fault being triggered. The later no-new-feedback arm also missed the event, but each arm contained only one revision per fold. These observations leave open whether the successful sample arose from feedback, revision variability or a change in the input distribution.

\clearpage
\section{Splitting a fixed budget between two input sources}
We compared 32 frozen generated inputs with an equal-budget mixture: the first 16 inputs from a mutation procedure followed by the first 16 from the generator. Both prefixes retained their copy of the starting input, and duplicate slots consumed budget. We fixed the allocation before evaluating eight previously unused implementations per task on 24 HumanEval tasks. The outcome records the first reference mismatch beyond slot one. A program already caught at slot one earns no additional credit.

\begin{table}[h]\centering\small
\caption{Paired additional-mismatch credit on 192 programs. No additional credit includes programs already detected at the shared first slot.}
\begin{tabular}{llr}\toprule
Generated 32 & Mixed 16 + 16 & Programs\\\midrule
Additional mismatch & Additional mismatch & 46\\
Additional mismatch & No additional credit & 0\\
No additional credit & Additional mismatch & 1\\
No additional credit & No additional credit & 145\\\bottomrule
\end{tabular}\end{table}

The mean advantage of the mixed allocation was 0.52 percentage points. One task improved and the other 23 tied. The paired task-bootstrap interval was 0 to 1.56 points. This result concerns additional mismatches relative to the common starting input; the complete EvalPlus suite was not the comparator.

\paragraph{Why did the extra slot matter?}
On HumanEval/0, the task asks whether two numbers at different positions are closer than a threshold. The mutation prefix produced the list $[1.0,2.0,3.9,4.0,5.0,2.2,1.0]$ with threshold $0.05$. The first and last entries are at different positions but have distance zero. The reference returned true. The target excluded pairs with equal values and returned false. That eighth mutation slot accounts for the sole gain over generation alone. It explains why the mixture helped on this panel without establishing that an even split is generally optimal.

\clearpage
\section{Adjudicating disputed failures}
\paragraph{An alphabet boundary on newly generated programs.}
We examined two fresh solutions per task from each of two model configurations (Kimi and Luna) on eight known HumanEval tasks, yielding 32 programs. The generated tests reported three disagreements, one on a Kimi solution and two on Luna solutions. All three involved the same input on HumanEval/66. The task requests a sum of ASCII codes for uppercase letters. Its executable input check accepts a Python string and its reference uses Python's Unicode-aware uppercase predicate.

The disputed string contained the lowercase letters U+00E9, U+03C9 and U+0436, their uppercase forms U+00C9, U+03A9 and U+0416, whitespace, and the ASCII suffix \texttt{ABCabcxyz}. Counting only the uppercase ASCII characters gives $65+66+67=198$. The reference also counted the three uppercase non-ASCII characters, giving $198+201+937+1046=2382$. The three programs returned 198. The execution discrepancy is reproducible, but the ASCII wording gives the programs a defensible interpretation. We counted zero unambiguous model defects in this check.

\paragraph{A line-ending control on contest submissions.}
In a separate standard-input study, one contest problem (Interesting Story) supplied eight target submissions. A second planned problem did not meet its construction-input requirements. A public starting input already rejected two of eight targets. Boundary inputs, the initial generator and the revised generator each rejected three in total. All three also rejected a submission labeled correct. Changing the line endings from LF to CRLF made that submission agree, but one reference program then disagreed. We retained the original LF results. Switching the convention until a particular solution passes would make the scorer depend on the target.

These cases suggest two controls when a new test changes a verdict. Check the exact domain promised by the problem, including character sets, and run the same representation through the references as through the target. When two interpretations remain defensible, report the execution difference and leave the semantic verdict unresolved.

\clearpage
\subsection{A formatting error that does justify a rejection}
Output representation can also conceal a genuine failure. The contest task \emph{Running for Gold} requires exactly one answer per test case. Contestants are compared across five rankings: one beats another if better in a majority, and the correct output is $-1$ if no contestant beats everyone. The following reduced single-case input reproduced a failure on a previously examined submission.

\begin{verbatim}
1
4
3 1 3 4 1
1 3 4 1 4
2 2 2 3 3
4 4 1 2 2
\end{verbatim}

An exhaustive pairwise check and two correct reference programs returned one line containing $-1$. The target printed $-1$ twice. It tested a proposed winner against the remaining contestants and printed a rejection on each loss. The values on both lines were individually plausible; the second line violated the one-answer requirement. Four submissions showed this same fault pattern. The reduced example explains one pattern, rather than four independent mechanisms.

\paragraph{How much can the output rule change the comparison?}
We revisited 168 previously executed program batches using their complete standard output. Eighty-nine passed, 58 returned a wrong value, 15 violated the output format, and six remained unresolved under the output resource limit. A format failure established that the batch failed without identifying which individual case was responsible. The original per-case results were retained alongside this retrospective whole-output analysis.

\begin{table}[h]\centering\small
\caption{Additional detections among submissions passing the public examples in the contest replay study. The two views reuse the same executions; the 32-slot column has a larger budget.}
\begin{tabular}{lrrr}\toprule
Scoring view & Replay 17 & Generated 17 & Generated 32\\\midrule
Original per-case parsing & 7 & 4 & 7\\
Whole-output requirement & 7 & 8 & 11\\\bottomrule
\end{tabular}\end{table}

Under the whole-output rule, four submissions were detected only by the generated 17-slot tests and three only by replay. This differs from the complete overlap on the HumanEval replay panel. The scoring convention, program population and input interface all changed across the two studies. A benchmark author should apply the same output rule to both input sources and show any disputed case that changes their comparison.

%% file: usaco_transfer.tex
\clearpage
\section{Frozen tests on 2026 USACO contest problems}\label{app:usaco-transfer}
Can a test generator built on a few contest submissions assess other submissions to the same problem? We selected two integer-output problems in each of Silver, Gold and Platinum from the first two 2026 USACO contests. The \href{https://huggingface.co/datasets/horizon-llm/USACO-Judge}{USACO-Judge archive} supplies C++ submissions from a mixture of models and people. We downloaded the original contest tests, matched all public examples, and checked the supplied reference programs against all 104 official input files.

\paragraph{Construction and controls.}
After removing exact whitespace-normalized duplicates and copies of the reference, we used a fixed hash ordering to assign four submissions per problem to construction and the remaining 174 to evaluation. GPT-5.6-Luna (medium reasoning) wrote one generator per problem and revised it once after seeing execution feedback on eight files from the four construction programs. On eight fresh seeds, we preferred the generator with more valid files, then more distinct wrong-output detections; ties favored the revision. The contest adaptation used whole input files, the released validator and reference, and no fallback or initial-witness search. Before running any held-out program we froze the generators, the 32 deployment seeds, their eight-file prefix, and two eight-file controls. Greedy selection covered distinct failures on the construction programs; random selection drew official files once without replacement. Our local timeout was five seconds. We counted output disagreements and recorded timeouts, execution failures and invalid slots separately.

\begin{center}\small
\begin{tabular}{lrrrrrr}\toprule
Task (USACO problem ID) & Targets & Full passes & Eligible & Generated & Greedy & Random\\\midrule
Silver 1567 & 23 & 5 & 0 & 0 & 0 & 0\\
Silver 1568 & 14 & 4 & 9 & 6 & 9 & 9\\
Gold 1547 & 27 & 9 & 2 & 1 & 2 & 2\\
Gold 1569 & 25 & 10 & 6 & 5 & 6 & 5\\
Platinum 1548 & 29 & 10 & 5 & 3 & 3 & 5\\
Platinum 1549 & 56 & 11 & 2 & 0 & 1 & 2\\
\midrule Total & 174 & 49 & 24 & 15 & 21 & 23\\\bottomrule
\end{tabular}
\end{center}

\paragraph{What changed beyond the full suite?}
Of 49 programs that passed every official file under local replay, 38 received 32 conclusive generated checks. One failed a frozen file. On \emph{Balancing the Barns}, each transfer removes one haybale and adds one bag of feed at the same barn. With one barn, initial amounts $(10^9,0)$ and $K=10^{18}$ transfers, the final imbalance must be $10^9-2K=-1{,}999{,}999{,}999{,}000{,}000{,}000$. An archived accepted submission returned $-1{,}000{,}000{,}002{,}000{,}000{,}005$. Its binary search used $-K-2{,}000{,}000{,}005$ as its lower bound, excluding the correct answer. It passed all 13 original files twice locally; their only one-barn case used $K=10$. We isolated the same case from frozen file 4, and the \href{https://usaco.org/current/data/sol_prob1_gold_season26contest2.html}{official editorial implementation} reproduced the arithmetic. Five generators produced 32 valid files each. On Lineup Counting Queries all 32 files failed validation and consumed their slots, leaving its full-suite passes untested by valid generated files.

\paragraph{What survived the eight-file budget?}
Among 24 held-out programs that passed all published samples and returned a wrong answer on at least one official file, generated tests exposed 15, greedy selection 21, and the fixed random draw 23. Generated tests left 2 eligible outcomes unresolved. On Supervision, the first generated file exposed a concrete scoring error: for 273 cows the required count modulo $10^9+7$ was 358,914,544, but one sample-passing submission returned 1,358,914,551. An independent calculation grouping subsets by their last selected coach reproduced the smaller value. The official suite also caught this program. The exact mean over uniformly drawn eight-file official subsets was 22.1 detections on this panel. These counts use the same number of files; file sizes and numbers of contest instances or queries differ. Across the five valid generators, the eight-file sets contained 1.36 MB of input, compared with 29.68 MB for greedy selection and 127.32 MB for the random draw. The six tasks describe this transfer and its failed build; their submissions do not constitute independent samples of new tasks.

%% file: usaco_third_contest.tex
\clearpage
\subsection{Confirmation on all eligible problems from the Third Contest}\label{app:usaco-third}
After the six-problem study on p.~\pageref{app:usaco-transfer}, we took every Silver, Gold and Platinum problem from the 2026 USACO Third Contest supported by the same integer-output checker. We kept the generator model, four-program construction split, execution feedback, single revision, acceptance rule, seeds, file budgets and baseline selectors fixed. All five generators and both eight-file selections were frozen before evaluating the 79 remaining submissions. All 160 generated files were valid. Each held-out program was evaluated on every official file and every generated file for its task.

\begin{center}\small
\begin{tabular}{lrrrrrr}\toprule
Task & Targets & Full passes & Eligible & Generated & Greedy & Random\\\midrule
Clash! & 13 & 3 & 8 & 7 & 8 & 8\\
Milk Buckets & 4 & 3 & 0 & 0 & 0 & 0\\
Good Cyclic Shifts & 25 & 8 & 5 & 4 & 5 & 4\\
Random Tree Generation & 23 & 7 & 1 & 1 & 1 & 1\\
All Pairs Shortest Paths & 14 & 10 & 1 & 1 & 0 & 1\\
\midrule Total & 79 & 31 & 15 & 13 & 14 & 14\\\bottomrule
\end{tabular}
\end{center}
Full passes are local replays of all official files; eligibility requires passing every public sample and returning a wrong output on an official file. The last three columns give definite detections with eight files per task.

\paragraph{A missed combination of legal inputs.}
On \emph{All Pairs Shortest Paths} (1596), each case asks for the sum of distances between pairs of points. Distances count crossed edges and cannot be negative. None of the 21 official files combined multiple cases with any case larger than ten points. The first frozen file combined four cases of sizes 12, 80, 500 and 4,200. Two programs that passed all 21 official files locally returned negative sums on the second case. Both returned the editorial answer of 8,457,545,235 when run on that case alone. Separate runs reproduced the original failures and the 21 official passes. The archive labels one program accepted and the other memory-limit exceeded. Thus the generated file exposes an error in an officially accepted submission and also reveals a wrong answer in a program the archive had already rejected for resource use.

A smaller post-hoc check makes the failure directly verifiable. Give the program two cases of 12 coincident points each, changing their common location between cases. Every pair within either case has distance zero. The accepted program returned zero for the first case and $-23{,}039{,}340{,}480$ for the second. The original frozen file determined the detection; this smaller input only explains it.

\paragraph{Detection under the eight-file budget.}
Generated tests caught 13 of the 15 eligible programs. Greedy selection caught 14, and the fixed random draw caught 14 with one further outcome unresolved. On problem 1596, generated tests caught the one eligible program and all eight greedy files passed it. Across the full cohort, generated files did not lead either comparison. Files varied substantially in size: the five eight-file sets contained 1.66, 62.80 and 135.66 MB of input for generated, greedy and random selection, respectively.

\paragraph{Execution boundary.}
We retained the previous local resource limits. On Random Tree Generation (1595) the reference program matched 19 of 21 official files under these limits. It matched the other two when rerun with a 64 MiB stack. We kept the original limits for all primary classifications and counted only wrong outputs as detections. The supplementary replay archive gives the program-by-file outcomes for this cohort separately.